\documentclass[10pt]{article}
\usepackage{amssymb}
\usepackage{amsmath}
\usepackage{epstopdf}
\usepackage[caption=false]{subfig}
\usepackage[numbers,sort&compress]{natbib}
\usepackage{xcolor}
\usepackage{fontsize}
\usepackage[margin=0.8in]{geometry}
\usepackage{graphicx}

 \renewcommand{\textsl}[1]{{#1}}
\bibpunct[, ]{[}{]}{,}{n}{,}{,}

\input{tcilatex}
\begin{document}

\title{\bf On Thermodynamics and Kinetics of Antisystems}
\author{  A.~Y. Klimenko \\ 
CMES, SoMME, The University of Queensland, Australia \\
Email: klimenko@mech.uq.edu.au \\   \\
{\small accepted:  Dec,5,2025 } \\  
{\small published:  {\bf Combustion Theory and Modelling}, 30(5), 529–564, 2026 } \\
{\small  (Special Issue in Honor of Professor Ulrich Maas) }
}

\maketitle

\begin{abstract}
This work explores the thermodynamics and kinetics of thermodynamic
antisystems, which possess a reversed arrow of thermodynamic time. Assuming
the existence of true randomness in the laws of nature, and allowing for
two-end boundary conditions, we show that antisystems are permitted by those
laws and may exist locally in our time, although they are generally not
observed in practice. We analyse energy exchange between systems and
antisystems, as well as their interaction with radiation, using generalised
kinetic and Einstein-type equations. These suggest that, while equilibrium
with antisystems is conceptually possible under certain conditions, it would
be dynamically unstable. This otherwise abstract analysis becomes
practically important when we ask a fundamental question: does antimatter
form thermodynamic systems (CP-invariant thermodynamics) or thermodynamic
antisystems (CPT-invariant thermodynamics)? Although challenging, this
question is experimentally testable and still awaits resolution. In most
cases, the laws of thermodynamics favour the transfer of energy and matter
from antisystems to systems, a process with cosmological implications for
the limited presence of antimatter in our epoch. Finally, we consider
whether bulk antimatter, if isolated, could realise antisystem behaviour in
practice. High-energy antiproton--antiproton collisions may be instrumental
in examining possible antisystem properties of antimatter. While other
approaches may be conceivable, this route appears to offer the most direct
and feasible experimental pathway---though it remains largely unexplored at
present. The philosophy of stochastic realism—which bears on time priming and physical irreversibility—is discussed in the Appendix. The Appendix also briefly outlines the cosmological implications of CPT-invariant thermodynamics. 

\end{abstract}

\tableofcontents

\changefontsize{10pt}

\section{Introduction}

This work overviews the thermodynamics and kinetics of \textit{antisystems}%
---that is, thermodynamic entities whose intrinsic thermodynamic time runs
in the opposite direction. The entropy of such objects increases in the
direction opposite to our time; consequently, their entropy either decreases
or remains constant when viewed from our temporal perspective. While a
universe populated exclusively by antisystems would not differ significantly
from our own, the perceived \textit{arrow of time} would simply point in the
reverse direction: the state with lower entropy would be perceived by
"anti-people" as the past and the state with higher entropy as the future.
This fundamental proposition was first introduced by Ludwig Boltzmann \cite%
{Boltzmann-book} over a century ago and has been discussed more recently by
Hans Reichenbach \cite{Reichenbach1971} and Huw Price \cite{PriceBook}.

The physical tradition of the time-symmetric approach to apparently causal
or time-directional effects can be traced back to the classical work of
Richard Feynman and John Wheeler \cite{FeynmanWheeler1949}, who proposed the
absorber theory of radiation based on time-symmetric electrodynamics.
Lawrence Schulman \cite{Schulman1999, Schulman1997} extended this
perspective in the context of statistical mechanics, investigating
time-symmetric boundary conditions using simplified dynamical models such as
Arnold's cat map. In this framework, he considered what we refer to here as
a system and an antisystem---two subsystems governed by time-symmetric
dynamics but subject to opposite temporal boundary conditions. Schulman
concluded that weak coupling between a system and an antisystem---each with
opposing arrows of time due to their respective special initial and final
conditions---results in only minor perturbations but, as the interactions
become stronger, one arrow of time tends to dominate, effectively overriding
the direction of the other. This work generated substantial interest within
the scientific community \cite{nature2000}.

This conceptual tradition is continued in the present work through a realist
view of random fluctuations and thermodynamically grounded interpretations.
Although now presented within a consistent methodological framework, these
ideas began as speculative and unconventional---so much so that I initially
hesitated to publish them. To my surprise, when I shared them with Ulrich
Maas, he not only understood the underlying reasoning but also offered
valuable insights that helped shape and strengthen the concepts. This
resulted in joint publications \cite{KM_JETC2013,KM2014}, and I wish to
acknowledge his substantial contribution to this work. The central idea of
this approach is that reversing the direction of thermodynamic time leads to
apparent \textit{negative temperatures}, indicating a fundamental
instability in thermodynamic interactions. Put simply, a thermodynamic
antisystem---if brought into contact with an ordinary system---would be
violently unstable \cite{Ent2017,Entr2025a}.

\textsl{While thermodynamic antisystems can be defined conceptually, the
principal practical question is whether they occur in the real world. For
reasons discussed later in this paper, the prime candidate for forming
antisystems is antimatter. Extending conventional thermodynamics from matter
to antimatter leaves two mutually incompatible possibilities: a \textit{%
symmetric} (\textit{CP-invariant}) option, in which antimatter forms
thermodynamic systems; and an \textit{antisymmetric} (\textit{CPT-invariant}%
) option, in which antimatter forms thermodynamic antisystems \cite%
{KM_JETC2013,KM2014,Ent2017,Entr2025a}. Exactly one of these mutually
incompatible options must hold in nature, but which one is unknown;
resolving this is an experimental question---albeit a challenging one. While
neither version has yet been confirmed experimentally, the CPT-invariant
version of thermodynamics is conceptually attractive because it links two
fundamental asymmetries: the arrow of time and the predominance of matter
over antimatter. The overwhelming majority of relevant publications assumes
symmetric thermodynamics; the sole notable exception known to the author is
due to G\'{a}bor Etesi \cite{Etesi2022}, who analysed early-Universe
evolution using the antisymmetric formulation.}

In this work, we analyse the thermodynamics and kinetics of antisystems, 
\textsl{unify and extend the results obtained previously}, and explore
whether---and how---the systemic or antisystemic behaviour of \textit{%
antimatter} can be experimentally detected.

\section{Cosmological perspective}

The \textit{thermodynamic arrow of time} cannot be analysed in isolation
from the Universe's fundamental properties---a subject treated in many
publications. It is useful to distinguish two related but different
questions: (i) what boundary conditions are imposed on the Universe, and
(ii) what detailed properties characterised the Universe at its beginning.

\subsection{Cosmological boundary conditions and the thermodynamic arrow of
time\label{sec21}}

Thomas Gold \cite{Gold1962} proposed that the increase in entropy is
physically linked to the \textit{expansion} \textit{of the Universe} and
speculated that, if this expansion were to reverse into contraction, it
might be accompanied by a decrease in entropy. James Hartle and Stephen
Hawking \cite{HH-NoBoundary1985} later explored \textit{time-symmetric}
models, envisioning a Universe symmetric with respect to its beginning and
its end. Such a view implies a Universe that begins with a \textit{%
low-entropy} Big Bang and ends with a \textit{low-entropy} Big Crunch\textit{%
---}a suggestion criticised by Roger Penrose \cite{Hawking-Penrose}, who
argued that neither gravitational expansion nor contraction alone determines
the direction of entropy change. Because the equations of general relativity
are time-reversible, the arrow of time must originate from special \textit{%
low-entropy initial conditions}. On that basis, a low-entropy Big Bang would
naturally evolve toward a high-entropy Big Crunch, and the thermodynamic
arrow should continue to point \textit{forward} even through any contracting
phase.

\textsl{An alternative formulation was developed by \textit{Lawrence Schulman%
} \cite{Schulman1973,Schulman1997}, who separated the contraction and
expansion phases of the Universe from the \textit{temporal boundary
conditions} imposed in the distant past and future. In his framework, the
arrow of time is not determined by gravitational dynamics but by those 
\textit{boundary conditions} at cosmological endpoints. To understand the
nature of time itself, one should avoid any \textit{a priori} discrimination
between past and future directions\textit{---}yet Penrose\textit{'}s
single-boundary approach does exactly that, enforcing a special low-entropy
beginning while rejecting any analogous final condition. Schulman\textit{'}s
proposal restores full temporal symmetry by imposing \textit{low-entropy
conditions} in both the distant past and the distant future. Superficially
this resembles Gold\textit{'}s scenario, but its physical interpretation is
quite different: the temporal boundaries are independent of cosmic expansion
or contraction and act as abstract constraints that define the global 
\textit{thermodynamic framework}. }

\textsl{Penrose's scepticism regarding final conditions can be viewed as an
appeal to \textit{Occam's razor}: since single- and double-boundary
formulations make similar predictions for our epoch and there is no direct
evidence of a low-entropy final state, imposing a second boundary is
unwarranted. Yet one might counter that adopting \textit{two temporal
boundary conditions} is conceptually richer and, in some respects, simpler,
providing a more complete framework for defining \textit{temporal symmetry} 
\cite{BoltzmannBridges2024}. Indeed, for describing the time symmetry of 
\textit{random processes}, two boundaries can be both more natural and more
transparent. In the present approach, introducing a second boundary
condition opens an additional range of physical behaviours that either exist
or could exist in our world and--- as discussed at the end of this
manuscript---are, at least in principle, \textit{experimentally testable}.
Philosophical debate should now give way to empirical checks against
reality. }

The Schulman conditions\textit{---two low-entropy temporal boundaries---}%
have been combined with the assumption that \textit{real (ontic) randomness}
is intrinsic to the physical world \cite{Entr2025a}. While most physical laws%
\textit{---}classical, quantum, and relativistic\textit{---}are \textit{%
deterministic} and \textit{time-symmetric}, such randomness functions as a 
\textit{time primer}: a subtle mechanism that breaks symmetry and initiates 
\textit{irreversibility}, leading to \textit{entropy increase}. This effect
must be extremely small, as the known dynamical laws are highly accurate,
but \textit{deterministic chaos} amplifies it, making the resulting
irreversibility both observable and dominant. Random fluctuations depend
sensitively on both initial and final temporal conditions, a dependence
captured mathematically by \textit{Markov bridges---}stochastic processes
constrained at two times \cite{BoltzmannBridges2024,Entr2025a}.
Consequently, Schulman's two-time boundary framework, when coupled with
intrinsic stochasticity, naturally gives rise to \textit{Markov-bridge}
descriptions of physical processes in a Universe that does not \textit{a
priori} distinguish between the directions of time. The conceptual
possibility of \textit{thermodynamic antisystems} thus arises not from the
certainty that such final conditions exist, but from the fact that physical
laws incorporating genuine randomness \textit{allow} them to be meaningfully
specified.

\subsection{The Universe at its origin}

\textsl{A substantial literature discusses the state of the very early
Universe after the Big Bang---an epoch of tiny length scales and extremely
high, relativistic temperatures---in which abundant particle--antiparticle
pair production and annihilation maintained a balance between \textit{%
radiation, matter and antimatter} \cite{KolbTurner1990}. By contrast, the
observable Universe today is dominated by matter, has relatively low
radiation density, and no confirmed bulk antimatter domains \cite%
{DodelsonSchmidt2020}. Explaining this contrast is the \textit{%
matter--antimatter asymmetry problem} \cite{DineKusenko2004}. \ }

\textsl{Broad explanatory routes commonly considered include:}

\begin{enumerate}
\item \textsl{an \textit{initially tiny asymmetry} (net baryon excess over
antibaryons) that survived after mutual annihilation;}

\item \textsl{\textit{baryon-number-violating microphysics} that allow
conversion of antimatter into matter (and back) and can dynamically generate
a net baryon excess; and}

\item \textsl{\ \textit{sequestration of antimatter in black holes} (or
otherwise hidden reservoirs).}
\end{enumerate}

\textsl{Route 1 reflect a standard account (e.g. \cite{DodelsonSchmidt2020})
\ posits a tiny primordial baryon excess produced by baryogenesis,
quantified by the baryon-to-photon ratio }$\sim 6\times 10^{-10}$\textsl{\ 
\cite{Planck2018}}$.$\textsl{\ As the Universe expanded and cooled, nearly
all baryon--antibaryon pairs annihilated, leaving that residual excess,
which is the matter we observe today. }

\textsl{Route 2 allows for the dynamical generation of a baryon excess,
but---per \textit{Sakharov's conditions}---it requires \textit{CP violation}
and departure from thermal equilibrium \cite{Sakharov1967}. While \textit{%
CPT-invariant (antisymmetric) thermodynamics} promotes compliance with the
Sakharov conditions and thermodynamically favours conversion of antimatter
into matter (see \cite{KM_JETC2013,KM2014} Section \ref{sec54}), there is no
direct experimental evidence up to date that microphysics violating baryon
numbers can exist in reality \cite{DineKusenko2004}. Despite extensive
searches, \textit{neutron--antineutron oscillations} (}$n\leftrightharpoons 
\bar{n}$)\textsl{---a leading probe of baryon-number violation---have not
been observed; if they occur at all, they must be extremely rare \cite%
{SuperK_2021nnbar}. If the conversion of antimatter into matter is
physically impossible, then whether such a conversion is thermodynamically
favoured (as in CPT-invariant thermodynamics) or not (as in CP-invariant
thermodynamics) is irrelevant. }

\textsl{Route 3 posits the sequestration of antimatter in black holes. While
it is certainly physically possible for antimatter to be captured by black
holes, classical black holes do not `prefer' antimatter over matter: they
attract both. Hence, any capture asymmetry calls for explanation. Etesi \cite%
{Etesi2022} astutely proposes that, under \textit{CPT-invariant
thermodynamics (his Proposal is equivalent to the main premise of
CPT-invariant thermodynamics)}, antimatter could collapse more readily than
matter into (primordial) \textit{black holes}. Our brief analysis in
Appendix B supports the physical coherence of this proposal and suggests
alternative thermal mechanism for its realisation. That said, current
mass-budget estimates \cite{BHMF1} suggest that the total mass in
black holes is \TEXTsymbol{<}1\% of baryonic matter, which constrains how
much antimatter could be `hidden' in this way on a global scale, although
these estimates may change with future data. }

\textsl{Another feature associated with \textit{CPT-invariant
(antisymmetric) thermodynamics}, when considered together with the hot Big
Bang scenario, is that it imposes constraints on the initial state of the
Universe, prohibiting large density variations and limiting the initial
entropy \cite{KM2014} (see Appendix B)}.

\section{Stochastic model for the laws of nature with two temporal conditions%
}

This section introduces a model for the laws of nature based on the
fundamental premise that physical randomness is an intrinsic feature of
nature. A key corollary of this assumption is that the fundamental equations
of nature---when they include random components---can admit both initial and
final temporal boundary conditions. These issues are discussed in the
Appendix A and result in a model based on stochastic differential equations 
\cite{Entr2025a}.

\subsection{Stochastic equations}

The presence of true randomness in the laws of nature can conventionally be
represented by a family of stochastic \textit{Markov diffusion processes} $%
\mathbf{x}_{t}=\mathbf{x}(t)=x_{t}^{1},x_{t}^{2},...,x_{t}^{n_{0}}$,
governed by a system of \textit{Stratonovich stochastic differential
equations} (SDEs): 
\begin{equation}
dx_{t}^{i}=a^{i}(\mathbf{x}_{t},t)dt+b^{ik}(\mathbf{x}_{t},t)\circ dw_{t}^{k}
\label{SDE}
\end{equation}%
The Einstein summation convention applies here and in the rest of the paper.
Under conditions discussed below, this formulation can be equivalently run
forward or backward in time. Here, $i,k=1,...,n_{0}$, and $w_{t}^{k}$ are
independent Wiener processes introducing genuine randomness into the system.
The first term in this equation, $dx_{t}^{i}/dt=a^{i}(\mathbf{x}_{t},t)$,
reflects the deterministic laws governing nature (i.e., classical, quantum,
and relativistic) in discrete form, while the second term $b^{ik}(\mathbf{x}%
_{t},t)\circ dw_{t}^{k}$ introduces random fluctuations priming irreversible
or time-directional processes. These fluctuations are assumed to be of very
small magnitude ($b^{ik}\ll a^{i}$) so that the deterministic laws remain
reasonably accurate. The random effects are integrated with and amplified by
deterministic chaos, which is common in complex dynamical systems. These
small truly stochastic fluctuations are referred to here as the \textit{time
primer}. \textsl{In the context of quantum mechanics, the random terms
priming non-unitary transformations are predominantly associated with
decoherence---that is, the randomisation of phases---which converts quantum
superpositions into quantum mixtures \cite%
{Milburn1991,Zeh2007,Schlosshauer2007}}.

This process is considered on the time interval $t\in \lbrack 0,t_{\text{%
{\tiny f}}}]$, subject to initial and final temporal boundary conditions: 
\begin{equation}
\text{a) }(\mathbf{x}_{t})_{t=0}=\mathbf{x}_{0},\quad \text{b) }(\mathbf{x}%
_{t})_{t=t_{\text{{\tiny f}}}}=\mathbf{x}_{t_{\text{{\tiny f}}}}  \label{tbc}
\end{equation}%
These conditions correspond to low-entropy initial and final states imposed
at $t=0$ and $t=t_{\text{{\tiny f}}}$, respectively, in line with Schulman's
proposal. While the presence of the initial condition (\ref{tbc},a) is
conventional, it is the inclusion of the final condition (\ref{tbc},b),
introduced by Schulman, that allows us to avoid \textit{a priori}
discrimination between the directions of time. The mathematical formulation
involving the SDE (\ref{SDE}) and the two boundary conditions (\ref{tbc}) is
commonly referred to as a \textit{Markov bridge}.

\subsection{Temporal symmetry}


It is commonly recognised that the laws of nature exhibit a significant
degree of temporal symmetry, although such symmetries can imply different
properties, at least because they can relate to two kinds of time reversal: 
\textit{symmetric} and \textit{antisymmetric} \cite{Entr2025a}. In symmetric
time reversal, the same process as the original process $\mathbf{x}(t)$ is
run backward in time: the reversed process is $\mathbf{x}_{\mathrm{sr}}(\bar{%
t})$ is the same function of $\bar{t}=-t$ $\ $as $\mathbf{x}(t)$ is the
function of $t$. Physical laws that remain invariant under this
transformation are called \textit{even-symmetric}. A law is even-symmetric
if the symmetrically time-reversed process yields the same model or set of
equations. Many deterministic equations exhibit time-reversal symmetry once
momenta and spins are appropriately reversed. Relativistic quantum field
theory is close to being time-symmetric, although not fully so: its
fundamental invariance is ensured only under the combined CPT
transformation, not under time reversal T alone.

Under \textit{antisymmetric} time reversal, the process follows the same
functional dependence $\mathbf{x}(t)$ but in reverse temporal order, i.e. $%
\mathbf{x}_{\mathrm{ar}}(\bar{t})=\mathbf{x}(-\bar{t})$ with the direction
of evolution inverted. Deterministic laws are \textit{odd-symmetric} if
their evolution can be reversed and solved backward in time without loss of
information---i.e. if the dynamics are bijective and conserve all degrees of
freedom. Consequently, odd-symmetric evolution must not produce irreversible
entropy changes, since such changes imply information loss.

For \textit{stochastic} models that incorporate genuine randomness, which
are of prime interest in this work, the definitions inevitably become more
restrictive, either referring to steady-state processes or requiring
symmetric application of temporal boundary conditions. Indeed, a random
process with one-sided initial conditions is \textit{a priori}
time-asymmetric. In this context, \textit{even symmetry} (which is also
referred to as the \textit{Kolmogorov reversibility}) means that the
statistical properties of a \textit{steady-state process} are preserved
under symmetric time reversal---so the time-reversed process appears
statistically indistinguishable from the forward one. Unlike odd symmetry,
even symmetry can be achieved only under statistically steady-state
conditions. \textsl{In contrast to even symmetry, odd symmetry requires that
the stochastic differential equation (\ref{SDE}) can be solved consistently
both forwards and backwards between prescribed initial and final conditions,
producing equivalent pathwise dynamics; that is, the forward-time and
backward-time models (which are linked by Anderson's time reversal) describe
the same stochastic process }$x_{t}$\textsl{. Having two temporal boundary
conditions is therefore essential for defining odd symmetry.} In general,
even and odd temporal symmetries are incompatible in the stochastic setting 
\cite{Entr2025a}.

In this work, we focus primarily on odd symmetry, which holds under the
following constraints on the model coefficients \cite{Entr2025a}:

\begin{equation}
\frac{\partial a^{i}}{\partial x^{i}}=0,\quad \frac{\partial b^{ik}}{%
\partial x^{i}}=0  \label{FP-cond}
\end{equation}%
These conditions ensure that there is no entropy change by dynamic terms and
no convergence or divergence in the dynamical trajectories, which would
otherwise result in irreversible loss of information forward or backward in
time.

\subsection{Factorisation of the probability distribution into direct-time
and reverse-time probabilities.}

Under conditions of odd temporal symmetry, the probability distribution
function (pdf) $f$ can be factorised as 
\begin{equation}
f(\mathbf{x},t)=\frac{\varphi (\mathbf{x},t)\,\psi (\mathbf{x},t)}{C_{f}}
\label{fact}
\end{equation}%
where $C_{f}$ is a normalisation constant, and the functions $\varphi (%
\mathbf{x},t)$ and $\psi (\mathbf{x},t)$ are also pdfs. These satisfy,
respectively, the \textit{direct-time} and \textit{reverse-time} \textit{%
Fokker--Planck} (Kolmogorov forward) equations with corresponding initial
and final conditions \cite{Entr2025a}: 
\begin{equation}
\frac{\partial \varphi }{\partial t}=-\frac{\partial a^{i}\varphi }{\partial
x^{i}}+\frac{\partial }{\partial x^{i}}\left( \sigma ^{ij}\frac{\partial
\varphi }{\partial x^{j}}\right) ,\quad \text{with }\varphi _{t=0}=\delta (%
\mathbf{x}-\mathbf{x}_{0})  \label{FP-fi}
\end{equation}%
\begin{equation}
\frac{\partial \psi }{\partial t}=-\frac{\partial a^{i}\psi }{\partial x^{i}}%
-\frac{\partial }{\partial x^{i}}\left( \sigma ^{ij}\frac{\partial \psi }{%
\partial x^{j}}\right) ,\quad \text{with }\psi _{t=t_{\text{{\tiny f}}%
}}=\delta (\mathbf{x}-\mathbf{x}_{t_{\text{{\tiny f}}}})  \label{FP-psi}
\end{equation}%
where $\quad \sigma ^{ij}=b^{ik}b^{jk}/2=\sigma ^{ji}$. Equation (\ref{FP-fi}%
) corresponds to solving (\ref{SDE}) forward in time with the initial
condition (\ref{tbc},a), while equation (\ref{FP-psi}) corresponds to
solving (\ref{SDE}) backward in time with the final condition (\ref{tbc},b).

This factorisation plays a central role in specifying the thermodynamic
properties of the Universe. While distributions $\varphi $ and $\psi $ are
coupled by the same dynamical trajectories $dx_{t}^{i}/dt=a^{i}(\mathbf{x}%
_{t},t),$ properties of $\varphi $ and $\psi $ are very different. The
distribution $\varphi $ describes the conventional Universe with low-entropy
initial conditions and no final constraints, whereas $\psi $ corresponds to
a "reverse-time" Universe, subject to low-entropy final conditions and no
initial ones. The latter is physically similar to the former but with a
reversed arrow of time. The complete physical reality is represented by the
overall distribution $f(\mathbf{x},t),$ which is jointly determined by $%
\varphi $ and $\psi $, and therefore incorporates both forward and backward
temporal influences. Nonetheless, equations (\ref{FP-fi}) and (\ref{FP-psi})
retain persistent parabolicity---direct for (\ref{FP-fi}) and inverse for (%
\ref{FP-psi})---throughout the entire lifetime of the Universe $0\leq t\leq
t_{\text{{\tiny f}}}$, and never reverse their directional character. This
is physically distinct from a single parabolic equation for $f$ in which the
sign of the diffusion coefficient $\sigma ^{ij}$ would shift from positive
(for $0\leq t\ll t_{\text{{\tiny f}}}$) to negative (for $0\ll t\leq t_{%
\text{{\tiny f}}}$).

Despite this structural asymmetry, the overall solution $f$ is effectively
dominated by direct-time parabolicity when $0\leq t\ll t_{\text{{\tiny f}}}$%
, and by inverse-time parabolicity when $0\ll t\leq t_{\text{{\tiny f}}}$.
Indeed, in the region $0\leq t\ll t_{\text{{\tiny f}}}$, the solution $%
\varphi $ evolves rapidly, while $\psi $ remains nearly constant; hence, $%
f=\varphi \psi /C_{f}\approx \varphi $. Conversely, in the final stages ($%
0\ll t\leq t_{\text{{\tiny f}}}$), $f\approx \psi $. Assuming $t_{\text{%
{\tiny f}}}$ is very large and $t\ll t_{\text{{\tiny f}}}$, it becomes
virtually impossible---both physically and observationally---to determine
whether any final condition has been imposed on the Universe. This issue is
discussed further in the paper.

\subsection{Direct-time entropy and reverse-time entropy}

The persistence of parabolicity in equations (\ref{FP-fi}) and (\ref{FP-psi}%
) allows us to introduce two semi-independent entropies: 
\begin{equation}
S_{\varphi }(t)=\int \varphi \ln \left( \frac{e}{\varphi }\right) d\mathbf{x}%
,\quad S_{\psi }(t)=\int \psi \ln \left( \frac{e}{\psi }\right) d\mathbf{x}
\end{equation}%
These correspond to the \textit{direct-time entropy} $S_{\varphi }$ and 
\textit{reverse-time entropy} $S_{\psi }$. It is straightforward to show
that $S_{\varphi }$ cannot decrease in time: 
\begin{equation}
\frac{dS_{\varphi }}{dt}=-\int \frac{\partial \varphi }{\partial t}\ln
(\varphi )\,d\mathbf{x}=\underset{_{=0}}{\underbrace{\int \varphi \frac{%
\partial a^{i}}{\partial x^{i}}\,d\mathbf{x}}}+\underset{=\Theta _{\varphi }}%
{\underbrace{\int \frac{\sigma ^{ij}}{\varphi }\frac{\partial \varphi }{%
\partial x^{i}}\frac{\partial \varphi }{\partial x^{j}}\,d\mathbf{x}}}%
=\Theta _{\varphi }\geq 0
\end{equation}%
and similarly, the reverse-time entropy $S_{\psi }$ cannot increase in time: 
\begin{equation}
\frac{dS_{\psi }}{dt}=-\int \frac{\partial \psi }{\partial t}\ln (\psi )\,d%
\mathbf{x}=\underset{=0}{\underbrace{\int \psi \frac{\partial a^{i}}{%
\partial x^{i}}\,d\mathbf{x}}}-\underset{\Theta _{\psi }}{\underbrace{\int 
\frac{\sigma ^{ij}}{\psi }\frac{\partial \psi }{\partial x^{i}}\frac{%
\partial \psi }{\partial x^{j}}\,d\mathbf{x}}}=-\Theta _{\psi }\leq 0
\end{equation}%
The direct-time entropy $S_{\varphi }$ is characteristic of the early stages
of evolution, during which $S_{\psi }$ remains nearly constant. Conversely,
the reverse-time entropy $S_{\psi }$ characterises the final stages, during
which $S_{\varphi }$ remains stable.  

Note that, despite the temporal symmetry of the overall formulation and the reversibility of the underlying dynamics, the time-priming influence of the stochastic terms is time-asymmetric (exhibiting either forward or backward parabolicity) and, because it changes entropy, irreversible.

\section{The effect of a possible final condition}

When both initial and final conditions are considered, irreversible physics
is described not by one, but by two distributions $\varphi $ and $\psi ,$
and by two entropies: $S_{\varphi }$ and $S_{\psi }$ and this has both
global and local implications considered in this section.

\subsection{Global (cosmological) effects}

\begin{figure}[h]
\begin{center}
\includegraphics[width=14cm,page=1,trim=1.2cm 2cm 1.4cm 9.6cm, clip ]{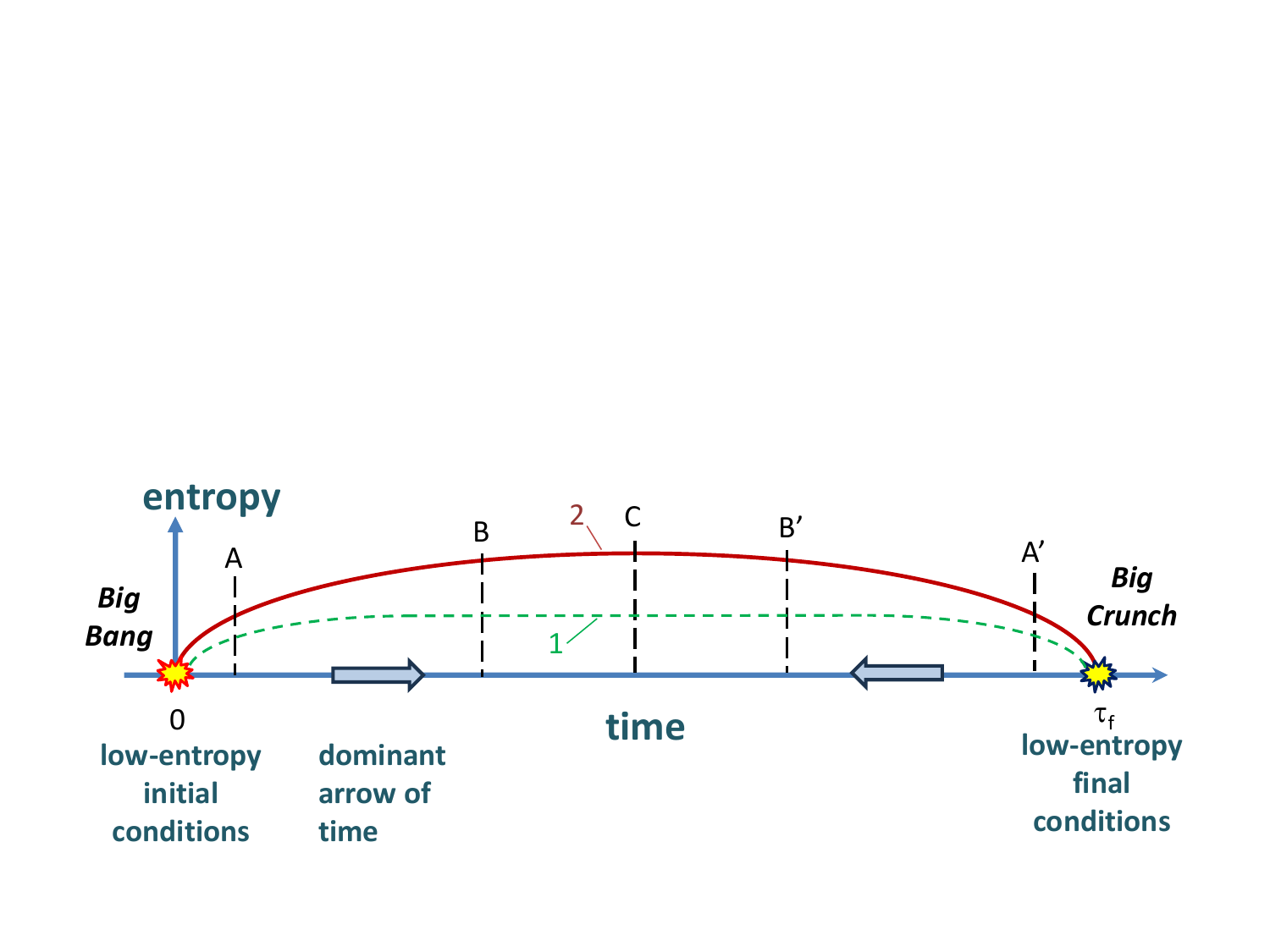}
\caption{Universe subject to Schulman’s time-symmetric temporal boundary conditions. Curve 1 evolves toward heat death before the final boundary conditions can influence our time, whereas Curve 2 does not reach heat death. Our world is located at point A and follows the conventional thermodynamic arrow of time. Some influence of the final boundary conditions may be present at point B. Points A$^\prime$ and B$^\prime$ are time-reversed analogues of A and B, respectively, with reversed thermodynamic arrows. Point C lies symmetrically between the initial and final boundary conditions and is equally influenced by both. While the final boundary condition may not be directly testable within our temporal frame, the existence of physical laws that permit such conditions does affect our world and is, in principle, testable. }
\label{fig1}
\end{center}
\end{figure}

The time-directional properties of these distributions and their associated
entropies remain persistent and unchanging throughout the lifetime of the
Universe, even though the relative influence of these distributions varies
most significantly over time. The possibility of detecting effects
associated with the evolution of both entropies depends on our location on
the \textit{world timeline}, as illustrated in Figure \ref{fig1} and
previously discussed by Schulman \cite{Schulman1997} and Tamm \cite{Tamm2021}%
.

Curve 1 describes the situation when A) the period of $S_{\varphi }$ growth
is followed by C) the \textit{heat death} of the Universe---when both
entropies are at their maximal levels---and only then by A$^{\prime }$), the
period of $S_{\psi }$ reduction. In this case, $S_{\psi }=\func{const}$ in
periods A and C, and $S_{\varphi }=\func{const}$ in periods C and A$^{\prime
}$. No information can be exchanged between temporal locations A and A$%
^{\prime }$. The presence of a final condition does not have any effect on
the global behaviour of the Universe within period A. The global presence or
absence of the final condition cannot be detected by any experiments
confined to period A. This neither confirms nor refutes the existence of a
final condition.

Curve 2 illustrates a situation where the period of $S_{\varphi }$ increase
partially overlaps with the period of $S_{\psi }$ decrease, encompassing the
locations B--C--B$^{\prime }$. In this case, small gradients of $\psi $ may
be present at location A, where $\varphi $ has large gradients and evolves
rapidly. While the presence of effects associated with the \textit{final
condition} can, in principle, be detected, practical determination appears
to be nearly impossible.

\begin{figure}[h]
\begin{center}
\includegraphics[width=14cm,page=2,trim=0cm 4.5cm 0cm 2.5cm, clip ]{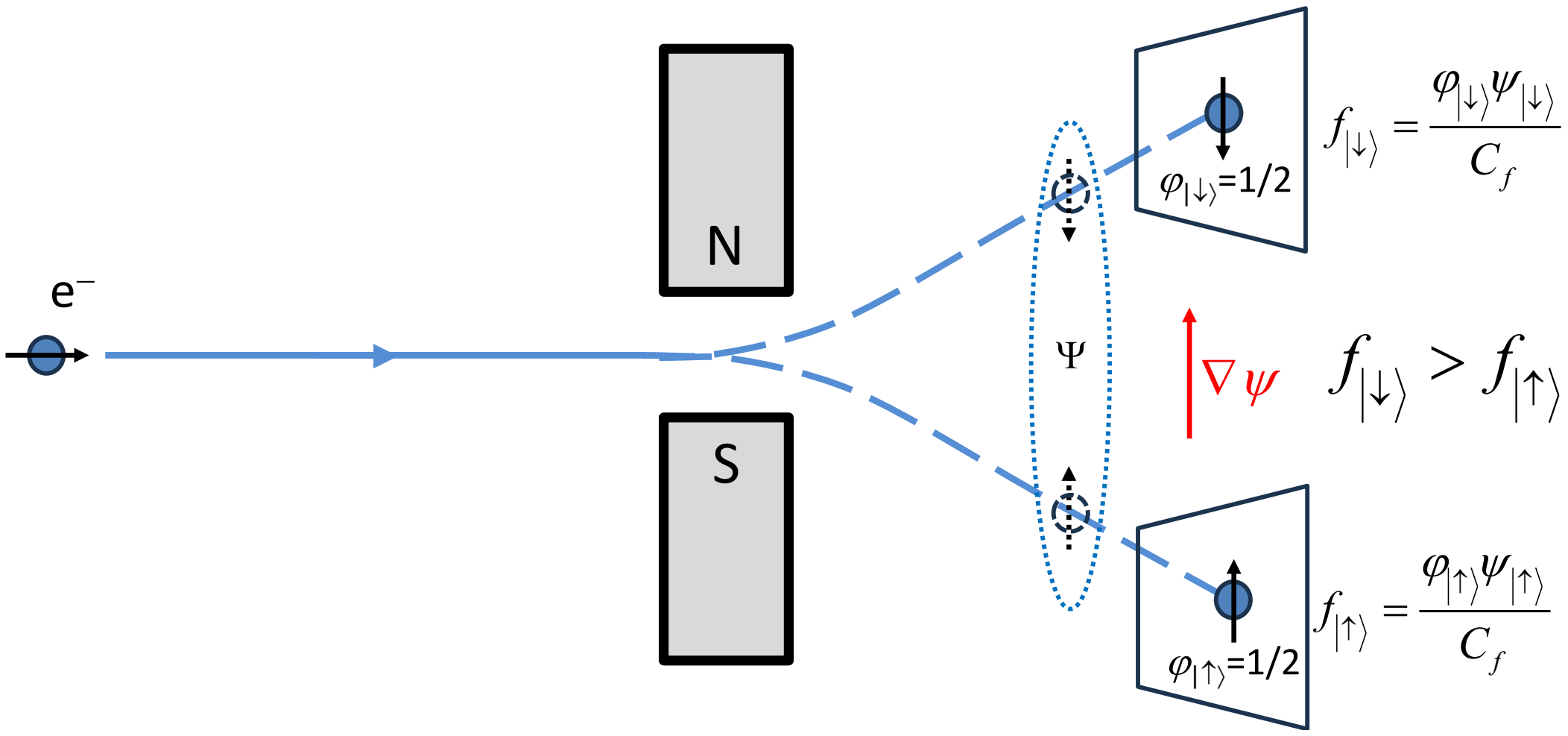}
\caption{ Stern-Gerlach Experiment on a Galactic Scale. The initial spin of the electrons is horizontal but as the beam passes through the magnetic field, it splits vertically into two components---spin up and spin down---due to the spin–magnetic field interaction. The split beams remain coherent, forming a pure quantum state: $\Psi = \frac{1}{\sqrt{2}} \left( \left| \uparrow \right\rangle + \left| \downarrow \right\rangle \right)$.  Decoherence occurs when the beams interact with measurement screens, leading to forward-time probabilities: $\varphi_{(\uparrow)} = \varphi_{(\downarrow)} = \frac{1}{2}$. However, if there exists a gradient in the reverse-time probability amplitude $\psi$ due to post-selection of the Schulman's final conditions, then observable asymmetries of the overall probability $f\sim\varphi\psi$ may arise—though detecting such differences might require an experiment on a galactic scale.  If decoherence instead occurs immediately at the point of beam splitting in the magnetic field, then the forward-time probabilities $f\sim\varphi\psi$ are determined at that location, and the outcomes for spin-up and spin-down states are strictly equal.}  
\label{fig2} 
\end{center}
\end{figure}

This can be illustrated by the Stern--Gerlach experiment shown in Figure~\ref%
{fig2}. An electron, initially prepared with its spin aligned horizontally,
enters a magnetic field and is deflected either upward or downward with
equal probabilities, $\phi =1/2$. Strictly speaking, prior to measurement,
the electron exists in a superposition of pure quantum states, $\Psi
=(|\uparrow \rangle +|\downarrow \rangle )/\sqrt{2}$, which, at least
theoretically, can maintain coherence over large distances. The evolution of 
$\Psi $ is unitary and unaffected by any stochastic components of our model
until these states interact with a macroscopic object (the screen) and
decohere. Due to interaction with the screen, the pure superposition state
decoheres into a mixed state that inherently involves physical randomness,
with probabilities $\phi _{|\uparrow \rangle }=1/2$ and $\phi _{|\downarrow
\rangle }=1/2$. The mixed state then collapses to either $|\uparrow \rangle $
or $|\downarrow \rangle $ with equal probability. If $\psi $ is exactly
constant, then $f=\phi $, and the final probabilities remain unaffected: $%
f_{|\uparrow \rangle }=1/2$ and $f_{|\downarrow \rangle }=1/2$.

At point A, which lies much closer in time to the initial state than to the
final condition, it is likely that $\psi $ is nearly constant and that the
entropy $S_{\psi }$ is close to its maximum, while $\phi $ exhibits large
gradients and $S_{\phi }$ is rapidly increasing in forward time. If $\psi $
has a small vertical gradient, then a bias may appear in the experiment such
that $f_{|\uparrow \rangle }\neq f_{|\downarrow \rangle }$, since $f\sim
\phi \psi $, and the values of $\psi $ differ slightly between the upper and
lower detection locations. This reflects the influence of post-selection by
final boundary conditions, which, in principle, could be detected. However,
detecting such an effect is extremely difficult in practice. A successful
experiment would likely require a galactic-scale setup to resolve the minute
gradients in $\psi $ and yield any appreciable deviation in $f$. Thus, the
influence of final conditions remains primarily a conceptual possibility
rather than a practical one.

The remaining question is whether, as our temporal location moves forward
from point A to point B or even C, the influence of the final condition
becomes more pronounced. However, it seems that global considerations based
on large-scale variations may become less relevant in this regime, as the
functions $\varphi $ and $\psi $ are likely to develop significant
small-scale structure, as discussed in the next section. Moving from points
A and B to A$^{\prime }$ and B$^{\prime }$ would not change our conclusions,
as this would merely reverse the perceived direction of time.

\subsection{The local (thermodynamic) effects}

While global considerations concern the question of whether low-entropy
final conditions are imposed on the Universe---and conclude that such
conditions are unlikely to be experimentally testable---local considerations
require only that the laws of nature allow a final condition to be applied,
regardless of whether such a condition is actually imposed on the Universe.
Ultimately, it is not the physical imposition of the final condition that
matters, but the fact that the laws of nature have the structure of
equations (\ref{FP-fi}) and (\ref{FP-psi}) which allow a local antisystem
with $\psi ^{(a)}\neq \psi _{e}$ to exist.

\textsl{Since we now consider two entropies $S_{\varphi }$ and $S_{\psi }$,
there are two types of \textit{availability}---each associated with a given
entropy not being at its maximum within the region under consideration.
These availabilities are fundamentally different and not convertible into
each other. Any experiment we conduct accesses the \textit{forward-time
availability }(or\textit{\ exergy}), while the presence of a small global
gradient in $\psi $ introduces only a minor stochastic bias in the joint
probability distribution $f\sim \varphi \psi $ due to post-selection by $%
\psi $. Post-selection implies that \textit{reverse-time availability }(or%
\textit{\ retro-exergy}) can also exist and, at least in principle, may have
more pronounced local effects. Conventional \textit{thermodynamic systems}
have entropy $S_{\varphi }$ that increases forward in time and therefore can
possess forward-time availability, whereas thermodynamic \textit{antisystems}
have entropy $S_{\psi }$ that decreases forward in time and can possess
reverse-time availability.}

We note first that the rate at which equilibrium is achieved varies greatly
across different parts of the Universe. Nothing in the laws of nature
prevents a small system from maintaining its availability over extremely
long timescales. For example, some near-stable heavy isotopes have lifespans
that exceed the age of the Universe by many orders of magnitude, while
others---such as Lead-208---are so long-lived that they are considered
effectively stable.

Hence, even if equilibrium $\varphi =\varphi _{e}$ is achieved in the
surroundings, a system with $\varphi ^{(s)}\neq \varphi _{e}$ and some
degree of isolation from interactions with its environment can remain in a
non-equilibrium (with respect to the environment) state for durations far
exceeding the age of the Universe. Similarly, while $\psi $ tends to
approach its equilibrium state and become nearly constant, $\psi =\psi _{e}$%
, local deviations $\psi ^{(a)}\neq \psi _{e}$ can persist for long times
backward in time and thus may still be present today---even if the final
conditions are imposed in the distant future. As discussed in the next
section, our world dominated by thermodynamic systems is a hostile
environment for thermodynamic antisystems. Hence, to survive backward in
time through our systemic world, an antisystem with reverse-time
availability $\psi ^{(a)}\neq \psi _{e}$ needs to be isolated from strong
interactions with the surrounding systems.

\textsl{The functions }$\varphi $\textsl{\ and }$\psi ,$\textsl{\ and the
corresponding entropies: }$S_{\varphi }$\textsl{\ and }$S_{\psi }$\textsl{\
describe the same physical object---as factorised but not conceptually
independent properties sharing the same deterministic dynamics }$%
a^{i}(x_{t},t)$\textsl{, and equations (\ref{SDE})-(\ref{FP-psi}) allow for }%
$\varphi $\textsl{\ and }$\psi $\textsl{\ to be non-constant simultaneously.
Yet, for reasons clarified below, we often assume that }$\psi ^{(s)}=\psi
_{e}$\textsl{\ and }$\varphi ^{(a)}=\varphi _{e}$\textsl{\ ---this means
that a system possesses only forward-time availability due to varying }$%
\varphi ^{(s)}\neq \varphi _{e}$\textsl{\ and is characterised by increasing 
}$S_{\varphi }^{(s)}$\textsl{\ and constant }$S_{\psi }^{(s)}$\textsl{,
while an antisystem possesses only reverse-time availability due to varying }%
$\psi ^{(a)}\neq \psi _{e}$\textsl{\ and is characterised by decreasing
(forward in time }$t$\textsl{) }$S_{\psi }^{(a)}$\textsl{\ and constant }$%
S_{\varphi }^{(a)}$\textsl{.}

\textsl{The laws of physics tend to preclude a thermodynamic system from
simultaneously possessing both systemic and antisystemic properties. If a
system and an antisystem are strongly coupled to form a unified physical
object with strong dynamic interactions and mixing, one of these properties
would overwhelm the other one (with exception of the special 50:50 case).
This scenario was outlined by Schulman \cite{Schulman1999} and is discussed
in the next section. \ }

\textsl{Presence of some occasional collapses does not change the systemic
nature of thermodynamic objects present in our world. For example, assume
that a measurement is performed over a quantum bit in a mixed state with
probabilities }$f_{|\uparrow \rangle }=1/2$\textsl{\ and }$f_{|\downarrow
\rangle }=1/2$\textsl{\ results in the final state }$|\uparrow \rangle $%
\textsl{. While reducing the uncertainty of a single degree of freedom
lowers its associated entropy, this in no way undermines the overall trend
towards increasing entropy once the entire system---the bit and the
measuring apparatus---is taken into account \cite{Klimenko_2019}. Occasional
episodes of derandomisation do occur in our world, but they are invariably
outweighed by growing uncertainty elsewhere.}

\textsl{Another possibility arises when the non-equilibrium components of }$%
\phi $\textsl{\ and }$\psi $\textsl{\ do not intermix but are associated
with different degrees of freedom (i.e. different subsystems) and possess
autonomous availabilities. In this case, some subsystems may have systemic
properties while others have antisystemic properties. These subsystems,
however, would interact in the same way as autonomous systems do, but
without the possibility of mutual isolation. As demonstrated previously \cite%
{KM_JETC2013,Ent2017} and discussed in the remainder of this work, such
interactions are likely to involve thermodynamic instabilities. Therefore, a
configuration with }$\phi ^{(s)}\neq \phi _{e}$\textsl{\ and }$\psi
^{(s)}\neq \psi _{e}$\textsl{, possessing both forward-time and reverse-time
availabilities, is expected to be thermodynamically unstable.}

Hence, either the thermodynamic arrows of time are forced to align, or a
violent thermodynamic instability ensues. Therefore deviations of $\phi
^{(s)}$ and $\psi ^{(a)}$ from$\ \phi _{e}$ and $\psi _{e}$ tend to be
associated with different systems, specifically with system "$s$", which has
forward-time availability, and antisystem "$a$"$,$ which has reverse-time
availability. Considering global evolution (illustrated by curve 2 in Figure %
\ref{fig1}), it is likely that at point C both $\phi $ and $\psi $ exhibit
substantial local variations, resulting in a multiplicity of systems and
antisystems that can exist in relative isolation. Likewise, antisystems are
much more likely to be present at point B than at point A, although
forward-time thermodynamics still dominates at point B.

\section{\textsl{Basics of antisymmetric (CPT-invariant) thermodynamics}}

\textsl{\ While thermodynamic antisystems are excluded in conventional
symmetric thermodynamics, they are allowed in its alternative, the
antisymmetric version of thermodynamics, which is based on general
principles associated with ontic stochastic processes and discussed in the
previous section. Conventional (CP-invariant) thermodynamics also presumes a
symmetric extension of thermodynamics from matter to antimatter, while
CPT-invariant thermodynamics relies on antisymmetric extension of
thermodynamics from matter to antimatter. In the latter framework,
antimatter forms thermodynamic antisystems: systems with the same state
variables and equations of state as ordinary systems, but with the opposite
direction of thermodynamic time. In this context, two distinct issues arise:
(1) the thermodynamic properties of antisystems when they interact with
systems, and (2) whether bulk antimatter should be treated as forming
systems (CP-invariant thermodynamics) or antisystems (CPT-invariant
thermodynamics). Here, we tend to use CPT-invariant language primarily when
discussing matter--antimatter relations, and antisymmetric language when
discussing the conceptual relations of systems and antisystems, although
both vocabularies overlap. While analysis of an isolated antisystem's
intrinsic properties is relatively straightforward; the central question
considered in this section is how a system and an antisystem can
interact---exchanging energy and particles---under antisymmetric conditions.
First, we must acknowledge the possibility of the scenario suggested by
Schulman \cite{Schulman1999}: a would-be antisystem, when strongly
interacting with a much larger system, may have its own entropy-decreasing
trajectory (forward in our time) overwhelmed by the entropy increase of the
surrounding system. This scenario illustrates the difficulty of maintaining
an antisystemic identity in a world dominated by systemic
thermodynamics---especially if elements of the antisystem interact more with
the environment than with each other. In the same way, properties of a
smaller system can be overwhelmed by a larger antisystem. Overall, we
outline the following possible outcomes of systemic--antisystemic
interactions within the framework of antisymmetric thermodynamics: }

\begin{enumerate}
\item \textbf{Weak (restricted) interactions} between a system and
antisystem, which preserve (anti-)systemic properties but result in some
energy and/or mass exchange. Here we distinguish:

\begin{enumerate}
\item Thermodynamic interactions of a system and antisystem, e.g. a small
antisystem embedded within our ordinary (systemic) environment.

\item Thermodynamic interactions of a system or antisystem with radiation

\item Like--like thermodynamic interactions (system with system or
antisystem with antisystem) fall within the scope of conventional
thermodynamics and are not discussed further here.
\end{enumerate}

\item \textbf{Strong (direct) interactions} can result in either:

\begin{enumerate}
\item \textbf{Dominance}: Systemic or antisystemic properties overwhelm
their counterpart and the system remains largely conventional when
considered from the intrinsic perspective

\item \textbf{Neutrality}: The matter and antimatter are present in equal
proportions (50:50 mixture) and, while a unified system is formed, it
acquires neither systemic nor antisystemic thermodynamic properties

\item \textbf{Variable time priming:} the proportions of matter and
antimatter are close to but deviate from neutrality
\end{enumerate}
\end{enumerate}

\subsection{Strong interactions and direct mixing}

\textsl{Consider a mixture containing particles and antiparticles, which
possess opposite time-priming properties:\textit{\ particles} undergo 
\textit{decoherence} while \textit{antiparticles} experience \textit{%
recoherence}. As a given particle or antiparticle undergoes frequent random
collisions with members of both groups, the statistically dominant
process---decoherence or recoherence---determines the overall thermodynamic
behaviour, irrespective of the microscopic properties of the selected
particle. Radiation, being decoherence-neutral, does not influence which
process dominates. Consequently, a mixture containing substantially more
particles than antiparticles constitutes a\textit{\ thermodynamic system},
whereas a mixture containing substantially more antiparticles than particles
constitutes a \textit{thermodynamic antisystem}. The macroscopic properties
of these two types of mixtures are therefore analogous, differing only in
the \textit{direction of thermodynamic time}. }

A 50:50 mixture of particles and antiparticles is has unusual properties:
the thermodynamic arrow points neither forward nor backward, so the total
entropy should remain constant---even though local composition and local
time-arrow orientation may fluctuate. A vanishing arrow of time does not
preclude motion: the mixture can flow as an ideal (nondissipative) fluid
with no entropy production. It need not be in conventional equilibrium and
may sustain gradients of thermodynamic forces; by symmetry, however, these
forces do not drive net fluxes. More exotic, nonfluid arrangements (e.g.,
regular patterns) could persist precisely because dissipation is absent, but
we regard such ordered states as unlikely. We therefore assume the system is
thermalised and describable by thermodynamic parameters, albeit generally
not in equilibrium.

\subsection{Thermal effects in restricted interactions of systems and
antisystems}

Considering both system and antisystem in isolation from each other and
reaching their internal equilibrium states that are not in equilibrium with
the environment, that is $\varphi ^{(s)}=\func{const}\neq \varphi _{e}$ and $%
\psi ^{(a)}=\func{const}\neq \psi _{e}.$ Their thermodynamic characteristics
are similar---except that thermodynamic time flows forward for the system
and backward for the antisystem. Hence, we can use intrinsic temperatures of
the system and antisystem---i.e. thermodynamic temperatures conventionally
defined by $T=dE/dS$ in terms of internal parameters. These temperatures
denoted by $T^{(s)}$ and $T^{(a)}$ enter the conventional thermodynamic
relation: 
\begin{equation}
dE^{(s)}=T^{(s)}dS_{\varphi }^{(s)}-P^{(s)}dV^{(s)}+\mu ^{(s)}dN^{(s)}
\end{equation}%
\begin{equation}
dE^{(a)}=T^{(a)}dS_{\psi }^{(a)}-P^{(a)}dV^{(a)}+\mu ^{(a)}dN^{(a)}
\end{equation}
\ \ where the internal energy $E$ intrinsic volume $V$, the number of
particles $N,$ pressure $P$, \ chemical potential $\mu $ are indexed by "$%
(s) $" for the system and "$(a)$" for the antisystem, and thermodynamically
defined by. 
\begin{equation}
P^{(s)}\overset{\func{def}}{=}\left( \frac{\partial E^{(s)}}{\partial V^{(s)}%
}\right) _{S_{\varphi }^{(s)},N^{(s)}};\ \ P^{(a)}\overset{\func{def}}{=}%
\left( \frac{\partial E^{(a)}}{\partial V^{(a)}}\right) _{S_{\psi
}^{(a)},N^{(a)}}  \label{EP}
\end{equation}%
\begin{equation}
\mu ^{(s)}\overset{\func{def}}{=}\left( \frac{\partial E^{(s)}}{\partial
N^{(s)}}\right) _{S_{\varphi }^{(s)},V^{(s)}};\ \ \mu ^{(a)}\overset{\func{%
def}}{=}\left( \frac{\partial E^{(a)}}{\partial N^{(a)}}\right) _{S_{\psi
}^{(a)},V^{(a)}}  \label{Emu}
\end{equation}%
These equations reflect the fact that both the system and antisystem are
thermodynamic systems, despite having opposite directions of thermodynamic
time. Note that systems generally possess two entropies $S_{\varphi }$ and $%
S_{\psi }$, but only one energy $E$.

Here, however, we are concerned with weaker interactions---i.e.,
interactions that are limited and, unlike in the previous subsection, allow
the antisystem to preserve its autonomous thermodynamic nature. In this
case, the antisystem is placed into a systemic environment but remains
largely isolated, preserving its intrinsic characteristics. A limited window
of interaction is opened at a specific moment, allowing a small amount of
energy $\delta Q$ to be transferred between the system and the antisystem.
We define $\delta Q$ as positive when energy is transferred from the
antisystem to the system in forward time, that is $\delta
Q=dE^{(s)}=-dE^{(a)}$.

We wish to understand how the antisystem is perceived from the perspective
of our systemic world, where the arrow of thermodynamic time is directed
forward. This formulation results in apparent negative temperatures. Indeed,
while the total entropy $S_{+}=S_{\varphi }+S_{\psi }$ is not required to
increase and may decrease, the quantity known as \textit{effective or
apparent entropy}, 
\begin{equation}
S_{\text{eff}}=S_{\varphi }-S_{\psi },  \label{Seff}
\end{equation}%
cannot decrease forward in time and thus exhibits behaviour analogous to
conventional entropy in standard thermodynamics. Therefore, the change in
effective entropy $\delta S_{\text{eff}}\geq 0$ must be non-negative forward
in time and will tend to be maximised under given constraints. We follow
previous publications \cite{KM_JETC2013,KM2014,Entr2025a} and determine
implications for apparent or effective values of thermodynamic parameters
associated with antisystem as they are seen by systemic observer.

After interactions the equation for the effective entropy%
\begin{equation}
\delta S_{\text{eff}}=\delta S_{\varphi }^{(s)}-\delta S_{\psi }^{(a)}=\frac{%
dE^{(s)}}{T^{(s)}}-\frac{dE^{(a)}}{T^{(a)}}=\left( \frac{1}{T^{(s)}}+\frac{1%
}{T^{(a)}}\right) \delta Q  \label{dQ}
\end{equation}
shows that $\delta S_{\text{eff}}>0$ \ favours $\delta Q>0,$ i.e.the
transfer of energy from antimatter to matter forward in our time. This
transfer continues until interaction is terminated or a physical limit is
reached, i.e. the antisystem falls into its ground state. The \textit{%
apparent temperature} of antimatter is then defined by 
\begin{equation*}
T_{\text{eff}}^{(a)}=-T^{(a)},
\end{equation*}%
that is, interaction with an antisystem of positive intrinsic temperature $%
T^{(a)}$ has the same entropy effect as interaction with a system at
negative temperature $T_{\text{eff}}^{(a)}=-T^{(a)}$. Negative temperatures
correspond to thermodynamically unstable or metastable states that can exist
only under special conditions. The inverted population in lasers is a
well-known example of such states. Negative temperatures are effectively
hotter than any positive temperature (including $T=\infty $) and can
spontaneously relax to produce work or coherent radiation.

Can an antisystem be in thermodynamic equilibrium with a system? If we
restrict ourselves to the domain of positive intrinsic temperatures, the
answer is negative. However, if the antisystem possesses a negative
intrinsic temperature $T^{(a)}<0$, then the effective temperature becomes $%
T_{\text{eff}}^{(a)}=-T^{(a)}>0,$ and thermodynamic equilibrium (in the
sense that $\delta S_{\text{eff}}=0$) can be achieved when $T_{\text{eff}%
}^{(a)}=T^{(s)}>0.$ In principle, equilibrium between system and antisystem
is also possible when the temperature of the system is negative $T^{(s)}<0$
and the intrinsic temperature of the antisystem is positive $T^{(a)}>0$ so
that $T^{(s)}=-T^{(a)}$.

Negative temperatures are possible only in systems with a limited number of
energy levels and typically represent unstable or metastable states. Systems
with negative temperatures cannot possess thermodynamic volume, as their
thermal energy can be fully converted---thermodynamically, with an
associated increase in entropy---into kinetic motion of their constituent
parts. The emergence of negative temperatures thus indicates that the
presence of a thermodynamic antisystem in a world populated by thermodynamic
systems is thermodynamically unstable (or at least metastable). An
antisystem would try to use any available opportunity to spontaneously dump
all its available energy into the surrounding systems, and this process
would not terminate until no further energy transfer is possible.
Thermodynamics also generally favours the transfer of mass from an
antisystem to a system (under positive intrinsic temperatures), if such
transitions are permitted by the underlying physical laws. This suggests
that antisystems cannot stably exist in our world and, therefore, are
generally absent under normal physical conditions.

\subsection{Mechanical effects of interactions of systems and antisystems}

Assume the \textit{system} and \textit{antisystem} are adiabatically
separated ($\delta Q=0$) and share a fixed total volume $V=V^{(s)}+V^{(a)}=%
\mathrm{const}.$ Consider a virtual volume change with $dV^{(s)}=-\,dV^{(a)}$
under adiabatic conditions ($\delta Q=0$). Using $\delta S=P\,dV/T$ at fixed 
$N$ and $E$ for each subsystem, the variation of (\ref{Seff}) is 
\begin{equation}
\delta S_{\mathrm{eff}}=\delta S_{\varphi }^{(s)}-\delta S_{\psi }^{(a)}=%
\frac{P^{(s)}}{T^{(s)}}\,dV^{(s)}-\frac{P^{(a)}}{T^{(a)}}\,dV^{(a)}=\left( 
\frac{P^{(s)}}{T^{(s)}}+\frac{P^{(a)}}{T^{(a)}}\right) dV^{(s)}.  \label{PV}
\end{equation}%
If $T^{(s)},T^{(a)},P^{(s)},P^{(a)}>0$, then the sign of $\delta S_{\mathrm{%
eff}}$ is the sign of $dV^{(s)}$; entropy increases when the system expands (%
$dV^{(s)}>0$) and the antisystem contracts ($dV^{(a)}<0$). \ However, the
interpretation of this behaviour is not straightforward. At first glance,
this seems contradictory: the pressure $P^{(a)}$ is positive and substantial
according to (\ref{EP}), while the spontaneous contraction of the
antisystem's volume implied by (\ref{PV}) would suggest that this pressure
should vanish. This apparent inconsistency warrants careful analysis.

\begin{figure}[h]
\begin{center}
\includegraphics[width=14cm,page=3,trim=6cm 5.5cm 7cm 7cm, clip ]{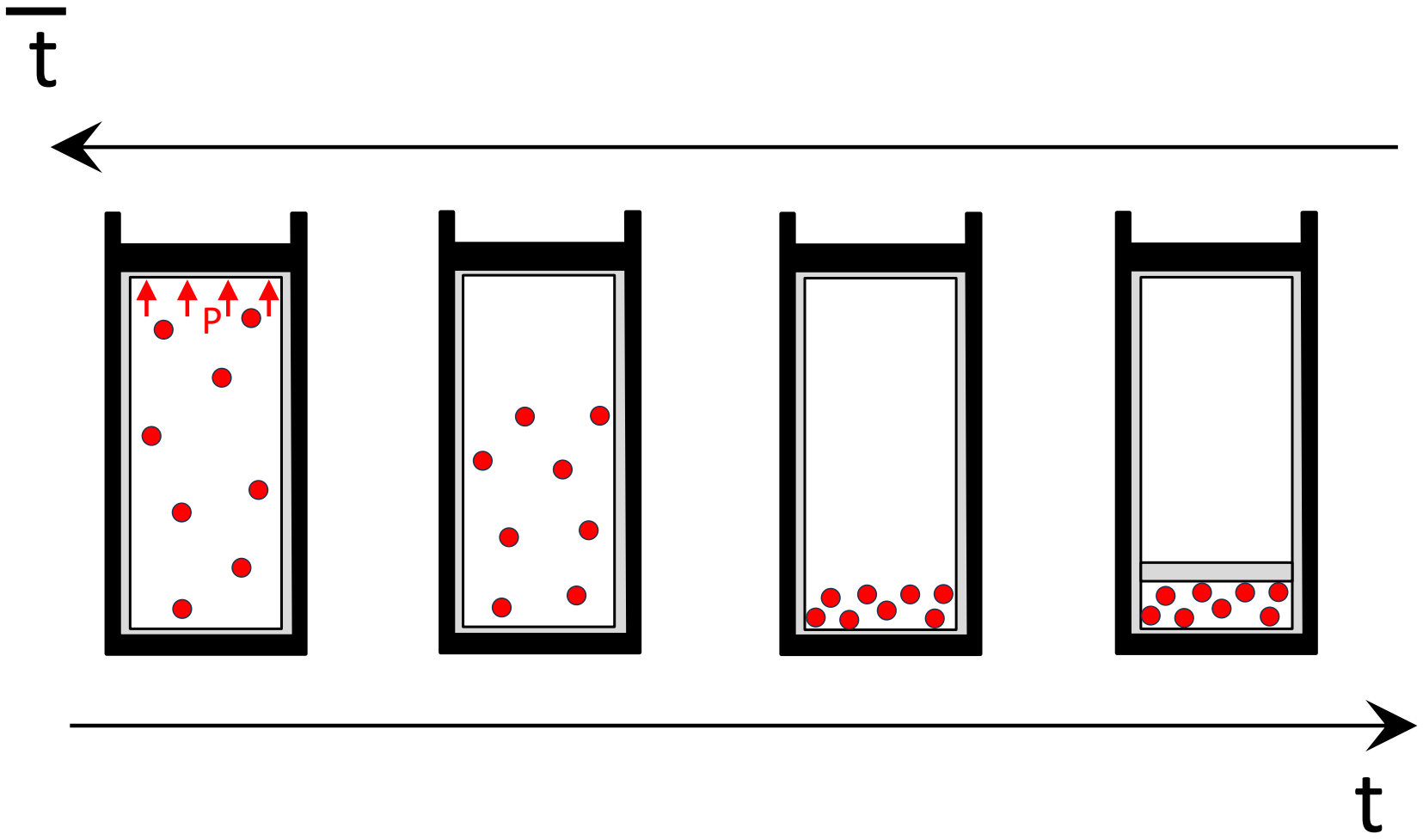}
\textsl{\caption{Spontaneous compression of an antisystem comprising an ideal gas of antiparticles to a small volume behind a trap potential. The antisymmetric time-reverse of this process is the free expansion of the gas once the trap potential is released.}}   
\label{fig3} 
\end{center}
\end{figure}

First, the antisystem's volume can indeed collapse in physical time $t$, as
illustrated in Figure \ref{fig3}, which shows an antisystem consisting of an ideal
gas of antiparticles confined within a cylinder by appropriate means. Such
behaviour is admissible as long as its antisymmetric time reverse of the
evolution represents a realistic process for an ordinary thermodynamic
system evolving forward in $\bar{t}$. Note that a free gas expansion (which
is adiabatic but not isentropic) must have a physical cause---such as
opening a trapdoor or removing a potential barrier---at the beginning of the
reverse-time evolution. This free release must be initiated by a change in
the environment, i.e. the removal of the barrier. Consequently, the
evolution of the antisystem forward in $t$ must be driven by a retrocausal
counterpart, i.e., by raising the potential barrier. Thus, an adiabatic
volume collapse is possible only under retrocausal conditions, implying the
presence of substantial external retro-exergy, which is exceedingly unlikely
in our environment dominated by the forward arrow of time.

Therefore, although antisystems display thermal antagonism and inherent
instability, their full range of mechanical behaviour requires strong causal
violations. How, then, would the volume of an antisystem evolve if it were
placed in our world? Its thermal state would be unstable, and the antisystem
would rapidly dump heat (or radiation) into the environment by every
available means, approaching a ground state $T^{(a)}\rightarrow 0$.
Consequently, the pressure of the antigas would also collapse ($%
P^{(a)}\rightarrow 0$), reducing the volume $V^{(a)}$ to its physically
attainable minimum, consistent with the prediction of equation (\ref{PV}).
In our world---dominated by increasing entropy and direct
causality---potential retrocausal processes would manifest not as observable
violations of causality but as thermodynamic instabilities.

Note that even if $T^{(s)}=T^{(a)}$, the system and antisystem are \textit{%
not} in mutual \textit{thermal equilibrium} (except in the limit $%
T^{(s)}=T^{(a)}=\infty $). If instead $T^{(s)}=T_{\mathrm{eff}%
}^{(a)}=-\,T^{(a)}$ (intrinsically negative temperature for the antisystem
allows for a thermal equilibrium between the system and antisystem), then
the antisystem cannot occupy a finite volume~\cite{LL5} and balancing the
volumes is impossible. The same conclusion applies to equilibration with $%
T^{(s)}<0$ and $T^{(a)}>0$.

\subsection{Thermodynamics of reactions between systems, antisystems and
radiation \label{sec54}}

The particle exchange depends on the chemical potentials $\mu ^{(s)}$ and $%
\mu ^{(a)}$. In the case where the system contains matter and the antisystem
contains antimatter, and when conversion processes (e.g. neutron-antineutron
oscillations\ $n\leftrightharpoons \bar{n}$) are allowed so that matter and
antimatter can autonomously convert to radiation and back (i.e. $%
2n\leftrightharpoons $ $n+\bar{n}\leftrightharpoons 2\gamma $), the
preferred energy transfer from antisystem to system implies a corresponding
preferred mass transfer. Since the system has a higher matter fraction and
the antisystem a higher antimatter fraction, the net tendency is a
conversion of antimatter into matter.

Therefore, if bidirectional conversion between antimatter and matter is
allowed, antisymmetric thermodynamics favours the conversion of antimatter
into matter forward in time and does not favour the reverse. If, however,
annihilation is allowed but direct interconversion between matter and
antimatter is not, a more intricate analysis that explicitly includes the
radiation component is required.

\textsl{In CP-invariant thermodynamics, decoherence dominates for both
matter and antimatter. In CPT-invariant thermodynamics, \textit{decoherence}
dominates \textit{matter}, whereas \textit{antimatter} is dominated by 
\textit{recoherence}. In either framework (CP- or CPT-invariant), \textit{%
radiation} is \textit{intrinsically neutral} with respect to decoherence vs.
recoherence \cite{Ent2017}. This does not mean radiation cannot decohere or
recohere; rather, any such episodes are induced by interactions with matter
or antimatter, not by an intrinsic bias of the radiation itself. }

\textsl{In antisymmetric thermodynamics, radiation in a 50:50 mixture---or
when acting purely as an energy transporter between antisystems and
systems---remains coherent, with a formally infinite effective temperature }$%
T_{\gamma }\rightarrow \infty $\textsl{\ and negligible entropy }$S_{\gamma
}\rightarrow 0$\textsl{\ (note that infinite effective temperature does not
necessarily imply in this context infinite energy of photons). As
antisystems usually exhibit apparent negative temperatures }$T_{\text{eff}%
}^{(a)}$, \textsl{their energy can be thermodynamically converted into
coherent radiation, much as occurs in lasers. However, radiation can also be
a constituent of a system or an antisystem; in that case its neutrality is
overridden by the prevailing trend, and radiation acquires entropy and a
finite temperature consistent with the surrounding. In particular, radiation
has positive entropy }$S_{\gamma }>0$\textsl{\ when is within systemic
surrounding, and negative (effective) entropy }$S_{\gamma }<0$\textsl{\ when
is placed into antisystemic surrounding.}

Finally, we consider a case when matter and antimatter cannot be converted
into each other but can annihilate 
\begin{equation}
p+\bar{p}\leftrightharpoons 2\gamma  \label{annih}
\end{equation}%
producing radiation. Both the system and antisystem are composed of
particles $p,$ antiparticles $\bar{p}$ and radiation $\gamma $. These
particles can be protons and antiprotons, electrons and positrons or other
relevant Fermions. Reaction (\ref{annih}) preserves the conserved scalar $%
N_{B}=N_{p}-N_{\bar{p}},$\ which represents the baryon number if protons and
antiprotons are considered. Particles dominate the system $N_{B}^{(s)}>0$,
while antiparticles are prevalent in the antisystem $N_{B}^{(a)}<0$. Without
interactions both systems are in equilibrium with respect to the reaction (%
\ref{annih})$,$ hence, $\mu _{p}^{(s)}+\mu _{\bar{p}}^{(s)}=2\mu _{\gamma
}^{(s)}=0$ and $\mu _{p}^{(a)}+\mu _{\bar{p}}^{(a)}=2\mu _{\gamma }^{(a)}=0$%
. \ Assuming overall neutrality and symmetry $N_{B}^{(s)}+N_{B}^{(a)}=0$
(i.e. that fractions of $p$ in the system and $\bar{p}$ in the antisystem
coincide), we obtain $\mu _{p}^{(s)}=\mu _{\bar{p}}^{(a)}=-\mu
_{p}^{(a)}=-\mu _{\bar{p}}^{(s)}>0.$ Hence, the change in effective entropy
determined by particle transmissions is 
\begin{eqnarray}
\delta S_{\text{eff}} &=&\delta S_{\varphi }^{(s)}-\delta S_{\psi
}^{(a)}=-\left( \frac{\mu _{p}^{(s)}}{T^{(s)}}+\frac{\mu _{p}^{(a)}}{T^{(a)}}%
\right) dN_{p}^{(s)}-\left( \frac{\mu _{\bar{p}}^{(s)}}{T^{(s)}}+\frac{\mu _{%
\bar{p}}^{(a)}}{T^{(a)}}\right) dN_{\bar{p}}^{(s)}  \label{SmuN} \\
&=&\mu _{p}^{(s)}\left( \frac{1}{T^{(a)}}-\frac{1}{T^{(s)}}\right)
dN_{B}^{(s)},\ \ \ \ \ \ \ dN_{B}^{(s)}=dN_{p}^{(s)}-dN_{\bar{p}%
}^{(s)}=-dN_{B}^{(a)}  \notag
\end{eqnarray}%
In conventional CP-invariant thermodynamics, particles would spontaneously
flow from higher to lower particle presence $dN_{B}^{(s)}\leq 0$
irrespective of the temperatures. According to equation (\ref{SmuN})
representing CPT-invariant thermodynamics, there is no thermodynamic force
driving particle transmission when intrinsic temperatures coincide $%
T^{(a)}=T^{(s)}$. However, as soon as the energy flow from the antisystem to
the system prescribed by (\ref{dQ}) increases $T^{(s)}$ and decreases $%
T^{(a)}$, the situation changes and thermo-diffusion emerges $dN_{B}^{(s)}>0$%
. The difference between intrinsic temperatures $T^{(a)}<T^{(s)}$ favours
transmission of particles from the antisystem to the system $dN_{p}^{(s)}>0$
and antiparticles from the system to the antisystem $dN_{\bar{p}}^{(s)}<0$.
Hence, thermodynamics initially favours only energy transition from
antisystem to system according to equation (\ref{dQ}) and the analysis of
the previous subsections, and then, when $T^{(a)}$ falls below $T^{(s)},$
unmixing of particles and antiparticles, amplifying the difference between
the system and antisystem \cite{KM2014}. Note the driving role of thermal
instability in what may be described as \textit{thermo-diffusive unmixing}
of matter and antimatter.

The most challenging case arises when radiation is part of the conventional
systemic environment but interacts with an antisystem---the kinetics of this
situation are analysed in the next section.

\subsection{Thermodynamics with variable time-priming}

In a 50:50 mixture of particles and antiparticles, thermodynamic time stalls
and entropy does not change in time. If however the ratio deviates slightly
from 50:50, the thermodynamic arrow acquires a small bias, pointing forward
or backward according to which component is in excess, and this is the most
complicated case to consider. The thermodynamic time $\tau $\ then satisfies
a time-priming equation 
\begin{equation}
\frac{d\tau }{dt}=\Phi \left( r\right) ,\ \ \ \ r=\frac{N_{p}-N_{a}}{%
N_{p}+N_{a}}=\frac{\rho _{p}-\rho _{a}}{\rho _{p}+\rho _{a}}
\end{equation}%
where $\Phi (0)=0$ as stated above, while $\Phi (\pm 1)=\pm 1$ corresponds
to thermodynamics of systems (+) or antisystems (-). \ Here, dimensionle$.$%
ss ratio $r$ can be defined in terms of particle and antiparticle\ numbers $%
N_{p}$ and $N_{a}$ or energy (mass) densities $\rho _{p}$ and $\rho _{a}$.
Radiation is neutral under these conditions, so its density $\rho _{\nu }$
does not enter the time-priming equation. The rate function $\Phi $ should
quickly approach $+1$ or $-1$ as $r$ deviates from $0$ and one of the
components becomes dominant.

Consider a non-equilibrium but thermalised state with the conventional arrow
of time. Let $\dot{S}_{0}=(dS_{\text{eff}}/dt)_{\text{sys}}>0$ denote the
baseline entropy-increase rate the system would have in the absence of
time-priming suppression. When the mixture is near the 50{:}50 state, the
actual rate of entropy change is limited by the rate of change of the
thermodynamic time: 
\begin{equation}
\frac{dS}{dt}=\dot{S}_{0}\,\frac{d\tau }{dt}=\dot{S}_{0}\,\Phi \left(
r\right)
\end{equation}%
For small composition imbalance $\left\vert r\right\vert \ll 1$ one may
expand $\Phi =\Phi ^{\prime }(0)\,r+...$ so that 
\begin{equation}
\frac{dS}{dt}=\dot{S}_{0}\,\Phi ^{\prime }(0)\,r
\end{equation}

Consider two thermalised systems A and B with rate factors $\Phi _{\text{A}}$
and $\Phi _{\text{B}}$ and temperatures $T^{(\text{A})}$ and $T^{(\text{B}%
)}. $ Let $\dot{Q}$ denote the rate of energy transfer from B to A: $\dot{Q}%
=dE^{(\text{A})}/dt=-dE^{(\text{B})}/dt.$ \ The associated entropy changes
are then moderated by the rate factors 
\begin{equation}
\frac{dS_{\text{eff}}}{dt}=\left( \frac{\Phi _{\text{A}}}{T^{(\text{A})}}-%
\frac{\Phi _{\text{B}}}{T^{(\text{B})}}\right) \dot{Q}
\end{equation}

The entropy changes of the two systems are then moderated by their
respective rate factors. For system A, the entropy increases at the rate $%
dS^{(\text{A})}/dt=\dot{Q}\Phi _{\text{A}}/T^{(\text{A})}$,

while for system B, the entropy decreases at the rate $dS^{(\text{B})}/dt=-%
\dot{Q}\Phi _{\text{B}}/T^{(\text{B})}$. Hence, the net or effective rate of
entropy change for the combined system is 
\begin{equation}
\frac{dS_{\text{eff}}}{dt}=\left( \frac{\Phi _{\text{A}}}{T^{(\text{A})}}-%
\frac{\Phi _{\text{B}}}{T^{(\text{B})}}\right) \dot{Q}
\end{equation}%
When both rate factors equal one $\Phi _{\text{A}}=\Phi _{\text{B}}=1$, this
expression reduces to the standard Clausius form, while $\Phi _{\text{A}}=1$
and $\Phi _{\text{B}}=-1$ yields (\ref{dQ}). The spontaneous direction of
heat flow corresponds to increasing total effective entropy, that is, heat
flows from the subsystem with lower $1/T_{\text{eff}}$ to that with higher $%
1/T_{\text{eff}}$ where $T_{\text{eff}}=T/\Phi .$ If one of the systems is
an antisystem ($\Phi <0$), this condition implies $T_{\text{eff}}<0$ and a
spontaneous flow of energy from an antisystem to system. Note that
conventional equality of intrinsic temperatures $T^{(\text{A})}=T^{(\text{B}%
)}$ does not constitute thermal equilibrium in systems with variable time
priming, requiring instead $T_{\text{eff}}^{(\text{A})}=T_{\text{eff}}^{(%
\text{B})}$. \ 

Consider example of the previous subsection, although any of A and B can now
represent both system or antisystem. Equlibrium is assumed within the
systems (i.e. $\mu _{p}=-\mu _{\bar{p}}$ for both A and B) but not between
the systems. The entropy change rate associated with flow of particles $%
N_{p} $ and antiparticles $N_{\bar{p}}$ from B to A is given by 
\begin{eqnarray}
\frac{dS_{\text{eff}}}{dt} &=&\left( \Phi _{\text{A}}\frac{\mu _{p}^{(\text{A%
})}}{T^{(\text{A})}}-\Phi _{\text{B}}\frac{\mu _{p}^{(\text{B})}}{T^{(\text{B%
})}}\right) \dot{N}_{p}+\left( \Phi _{\text{A}}\frac{\mu _{\bar{p}}^{(\text{A%
})}}{T^{(\text{A})}}-\Phi _{\text{B}}\frac{\mu _{\bar{p}}^{(\text{B})}}{T^{(%
\text{B})}}\right) \dot{N}_{\bar{p}} \\
&=&\left( \Phi _{\text{A}}\frac{\mu _{p}^{(\text{A})}}{T^{(\text{A})}}-\Phi
_{\text{B}}\frac{\mu _{p}^{(\text{B})}}{T^{(\text{B})}}\right) \dot{N}_{B},\
\ \ \ \ \ \dot{Q}_{B}=\dot{Q}_{p}-\dot{Q}_{\bar{p}}
\end{eqnarray}%
If we extend thermodynamic-field theory to include variable time-priming,
the conventional driving forces of non-equilibrium thermodynamics, $\nabla
(1/T)$ and $\nabla (\mu /T)$, are replaced by the modified forces $\nabla
(\Phi /T)$ and $\nabla (\Phi \mu /T)$. These account for the local
modulation of the thermodynamic rate of entropy increase by the time-priming
factor $\Phi $. In conventional thermodynamics $\Phi \equiv 1$.

\section{Symmetric and antisymmetric kinetic equations}

This section generalises kinetic equations to account for potential
interactions between a system and an antisystem, under the assumption of a
strong dominance of the \textit{forward arrow of time}, as observed in our
universe.

At the microscopic level, the directional properties of time are manifested
through \textit{decoherence}, which converts \textit{pure quantum states}
into \textit{mixed states} and increases entropy. While decoherence
dominates in conventional systems, recoherence---the time-reversed analogue
of decoherence---is expected to dominate in antisystems, in accordance with
their defining properties. \ 

An analysis based on the \textit{Pauli master equation}, incorporating both 
\textit{decoherence} and \textit{recoherence}, leads to a novel form of
kinetic equation applicable to both \textit{systems} and \textit{antisystems}
\cite{SciRep2016}. This framework can be extended to radiation; however,
consistency with Einstein's kinetic equations for the emission and
absorption of radiation requires that \textit{radiation} remains \textit{%
decoherence-neutral} --- see \cite{Ent2017} for detailed conceptualisation
of this neutrality.

The classification of systems according to the dominant \textit{time-priming
process} is summarised in Table 1. This table does not imply that
recoherence is impossible in thermodynamic systems, or that decohering or
recohering effects cannot occur in radiation. Rather, it identifies the 
\textit{dominant} tendency in each type of system. According to its
definition, \textit{decoherence is a time-directional process}, reflecting a
preferred direction in the evolution of quantum correlations. 
\begin{table}[h]
\caption{Classification of systems by dominant time-priming process}
\label{tab:timepriming}\centering
\begin{tabular}{ll}
\textbf{Type of System} & \textbf{Dominated by} \\ 
Thermodynamic system & Decoherence \\ 
Radiation & Decoherence-neutral \\ 
Thermodynamic antisystem & Recoherence \\ 
& 
\end{tabular}%
\end{table}

Although deriving such kinetic equations from first principles is complex 
\cite{SciRep2016,Ent2017}, we adopt here a more empirical approach based on
analogies with conventional kinetics and consistency with entropy dynamics
and equilibrium conditions. Two cases are considered below: (i) energy
exchange between two systems, and (ii) interaction between a system and an
antisystem.

\subsection{Kinetics of energy exchange between systems and antisystems}

Consider two thermodynamic systems, A and B, whose elements may be in either
the (1) ground state $A_{1}$, $B_{1}$ or (2) excited state $A_{2}$, $B_{2}$.
These states share the same energy gap $\Delta E$, such that the exchange of
energy proceeds via the reversible reaction: 
\begin{equation}
\text{A}_{1}+\text{B}_{2}\rightleftharpoons \text{A}_{2}+\text{B}_{1}.
\end{equation}%
We compare two scenarios:

\begin{description}
\item[I)] Both A and B are thermodynamic systems.

\item[II)] \textit{\ }A is a thermodynamic antisystem (denoted by $a$),
while B is a thermodynamic system (denoted by $s$).
\end{description}

These cases are governed by the following kinetic equations \cite{Ent2017}
for the population numbers $N_{i}^{(\#)}$ ($i=1,2$), where the superscript $%
(\#)$ denotes any specific system: 
\begin{align}
\text{I)}\quad -\frac{dN_{1}^{(\text{B})}}{dt}& =\frac{dN_{2}^{(\text{B})}}{%
dt}=\frac{dN_{1}^{(\text{A})}}{dt}=-\frac{dN_{2}^{(\text{A})}}{dt}  \notag \\
& =C_{1}N_{2}^{(\text{A})}N_{1}^{(\text{B})}-C_{2}N_{1}^{(\text{A})}N_{2}^{(%
\text{B})}, \\
\text{II)}\quad -\frac{dN_{1}^{(s)}}{dt}& =\frac{dN_{2}^{(s)}}{dt}=\frac{%
dN_{1}^{(a)}}{dt}=-\frac{dN_{2}^{(a)}}{dt}  \notag \\
& \underset{N_{i}^{(\#)}>0}{=}%
C_{1}N_{1}^{(a)}N_{1}^{(s)}-C_{2}N_{2}^{(a)}N_{2}^{(s)}.
\end{align}%
Conventional kinetic equations \cite{WMD2006} are characterised by
determining the probability of collisions in terms of molecular
concentrations prior to each collision, i.e. by pre-conditioning. In case
II, conventional pre-conditioning of case I is replaced by post-conditioning
for the antisystem, necessitating the constraint $%
N_{1}^{(a)},N_{2}^{(a)},N_{1}^{(s)},N_{2}^{(s)}>0$ to remain within the
physical domain of non-negative populations.

The kinetic coefficients must satisfy the detailed balance conditions: 
\begin{align}
\text{I)}\quad g_{2}^{(\text{B})}g_{1}^{(\text{A})}C_{2}& =g_{2}^{(\text{A}%
)}g_{1}^{(\text{B})}C_{1}=C, \\
\text{II)}\quad g_{2}^{(a)}g_{2}^{(s)}C_{2}& =g_{1}^{(a)}g_{1}^{(s)}C_{1}=C,
\end{align}%
where $g_{i}^{(\#)}$ is the degeneracy (number of microstates) of state $i$
in system $\#$, and average occupations are defined as $n_{i}^{(%
\#)}=N_{i}^{(\#)}/g_{i}^{(\#)}$.

Expressed in terms of these average occupations, the equations become: \ \ 
\begin{align}
\text{I)}\quad -\frac{dN_{1}^{(\text{B})}}{dt}& =C\left( n_{2}^{(\text{A}%
)}n_{1}^{(\text{B})}-n_{1}^{(\text{A})}n_{2}^{(\text{B})}\right) , \\
\text{II)}\quad -\frac{dN_{1}^{(s)}}{dt}& \underset{n_{i}^{(\#)}>0}{=}%
C\left( n_{1}^{(a)}n_{1}^{(s)}-n_{2}^{(a)}n_{2}^{(s)}\right) ,
\end{align}%
under condition $n_{1}^{(a)},n_{2}^{(a)},n_{1}^{(s)},n_{2}^{(s)}>0$.

The equilibrium occupations follow the Gibbs distribution: 
\begin{equation}
\exp \left( -\frac{\Delta E}{k_{B}T^{(s)}}\right) =\frac{n_{2}^{(\text{A})}}{%
n_{1}^{(\text{A})}}=\frac{n_{2}^{(\text{B})}}{n_{1}^{(\text{B})}}=\frac{%
n_{2}^{(s)}}{n_{1}^{(s)}}=\frac{n_{1}^{(a)}}{n_{2}^{(a)}},
\end{equation}%
where the last equality reflects the requirement for an antisystem to
achieve equilibrium with a system at temperature $T^{(s)}$ by adopting an
intrinsic temperature of the antisystem $T^{(a)}=-T^{(s)}$ and $k_{B}$
denotes Boltzmann constant. Assuming that $T^{(s)}>0,$ negative intrinsic
temperature of the antisystem $T^{(a)}<0$ implies an inverted population $%
n_{2}^{(a)}>n_{1}^{(a)}$, a condition achievable due to the two-level
structure of the antisystem.

Note that interactions between two systems lead to a stable equilibrium,
while system--antisystem interactions are inherently unstable: any
perturbation away from equilibrium drives the antisystem toward either the
intrinsic ground state ($n_{2}^{(a)}=0$) or the intrinsic roof state ($%
n_{1}^{(a)}=0$). The ground state is more probable, as more common initial
positive intrinsic temperatures ($T^{(a)}>0$) would lead the antisystem to
falling into the ground state after interactions with a system. Here, we
assume that the system is larger than the antisystem, otherwise it is the
system that would finish up in its ground or roof state. The possibility of
having a \textit{thermal equilibrium} between systems and antisystems
requires negative intrinsic temperatures, which require special conditions
difficult to achieve. Yet, the kinetic equations show that this equilibrium
is unstable.

Both kinetic processes satisfy the condition of increasing effective
entropy, defined as: 
\begin{equation}
S_{\text{eff}}=k_{B}\sum_{i}\theta _{i}g_{i}n_{i}(1-\ln n_{i}),
\end{equation}%
with temporal derivative: 
\begin{equation}
\frac{dS_{\text{eff}}}{dt}=-k_{B}\sum_{i}\theta _{i}g_{i}\frac{dn_{i}}{dt}%
\ln n_{i},
\end{equation}%
where the indicator function $\theta _{i}$ classifies each component: 
\begin{equation}
\theta _{i}=%
\begin{cases}
+1, & \text{if }i\in \text{system}, \\ 
0, & \text{if }i\in \text{radiation}, \\ 
-1, & \text{if }i\in \text{antisystem}.%
\end{cases}%
\end{equation}

Substituting the kinetic equations yields: 
\begin{align}
\text{I)}\quad \frac{dS_{\text{eff}}}{dt}& =k_{B}C\left( n_{1}^{(\text{A}%
)}n_{2}^{(\text{B})}-n_{2}^{(\text{A})}n_{1}^{(\text{B})}\right) \ln \frac{%
n_{1}^{(\text{A})}n_{2}^{(\text{B})}}{n_{2}^{(\text{A})}n_{1}^{(\text{B})}}%
\geq 0, \\
\text{II)}\quad \frac{dS_{\text{eff}}}{dt}& =k_{B}C\left(
n_{2}^{(a)}n_{2}^{(s)}-n_{1}^{(a)}n_{1}^{(s)}\right) \ln \frac{%
n_{2}^{(a)}n_{2}^{(s)}}{n_{1}^{(a)}n_{1}^{(s)}}\geq 0,
\end{align}%
demonstrating the \textit{non-negativity of entropy production} in both
cases and affirming validity of the kinetic equations.

\subsection{Kinetics of interaction of radiation with systems and antisystems%
}

This subsection considers a thermodynamic system A, whose elements possess
two energy levels, $\text{A}_{1}$ and $\text{A}_{2}$, separated by an energy
gap $\Delta E$. Transitions between these levels involve the emission or
absorption of a photon $\nu $ with energy $h\nu =\Delta E$, as described by
the reaction: 
\begin{equation}
\text{A}_{2}\rightleftharpoons \text{A}_{1}+\nu
\end{equation}%
Here, $h$ is \ the Planck constant and $\nu $ is frequency.

We consider two cases:

\begin{description}
\item[I)] A is a thermodynamic system (denoted by $s$),

\item[II)] A is a thermodynamic antisystem (denoted by $a$).
\end{description}

\textsl{In both cases, radiation is considered within the framework of 
\textit{conventional causality}, where initial conditions are determined by
an overwhelmingly systemic environment \cite{Ent2017}. This implies that 
\textit{radiation} possesses \textit{positive entropy}. As noted previously,
this may lead to \textit{apparent CPT violations} arising from the fact that
a complete CPT transformation would require replacing matter with antimatter
throughout the entire environment---an impossible condition \cite{K-PhysA}.
In this discussion, radiation is treated as part of the \textit{systemic
environment} while simultaneously interacting with \textit{antimatter}.}

The kinetics of interaction between matter and radiation is described by the
following equations: 
\begin{align}
\text{I)}\quad \frac{1}{h\nu }\frac{d\rho _{\nu }}{dt}& =\frac{dN_{1}^{(s)}}{%
dt}=-\frac{dN_{2}^{(s)}}{dt}=A_{21}N_{2}^{(s)}+B_{21}\rho _{\nu
}N_{2}^{(s)}-B_{12}\rho _{\nu }N_{1}^{(s)} \\
\text{II)}\quad \frac{1}{h\nu }\frac{d\rho _{\nu }}{dt}& =\frac{dN_{1}^{(a)}%
}{dt}=-\frac{dN_{2}^{(a)}}{dt}\underset{^{N_{i}^{(a)}>0}}{=}%
A_{21}N_{1}^{(a)}+B_{21}\rho _{\nu }N_{1}^{(a)}-B_{12}\rho _{\nu }N_{2}^{(a)}
\end{align}%
Equation I is the standard form introduced by Albert Einstein \cite%
{Einstein1917}. Equation II is a modified form incorporating
post-conditioning, appropriate for antisystems. The coefficients are defined
via Einstein's relations: 
\begin{equation}
A_{21}=B_{21}\rho _{\nu }^{0},\quad \rho _{\nu }^{0}=\frac{8\pi h\nu ^{3}}{%
c^{3}}=h\nu g_{\nu },\quad g_{\nu }=\frac{8\pi \nu ^{2}}{c^{3}}
\end{equation}%
where $c$ is the speed of light, and the detailed balance conditions: 
\begin{equation}
\text{I)}\quad g_{1}B_{12}=g_{2}B_{21}=B,\qquad \text{II)}\quad
g_{2}B_{12}=g_{1}B_{21}=B
\end{equation}%
Here, $N_{1}^{(\#)}$ and $N_{2}^{(\#)}$ denote population numbers, $\rho
_{\nu }$ is the radiation energy density at frequency $\nu $, and $g_{1}$, $%
g_{2}$, and $g_{\nu }$ are the degeneracies of the corresponding states.

Introducing the photon number density: 
\begin{equation}
N_{\nu }=\frac{\rho _{\nu }}{h\nu }=g_{\nu }n_{\nu },\qquad n_{\nu }=\frac{%
\rho _{\nu }}{\rho _{\nu }^{0}},\qquad N_{i}=g_{i}n_{i},\quad i=1,2
\end{equation}%
the kinetic equations become \cite{Ent2017}: 
\begin{align}
\text{I)}\quad \frac{dN_{\nu }}{dt}& =\frac{dN_{1}^{(s)}}{dt}=-\frac{%
dN_{2}^{(s)}}{dt}=B\rho _{\nu }^{0}\left( n_{2}^{(s)}+n_{\nu
}n_{2}^{(s)}-n_{\nu }n_{1}^{(s)}\right) \\
\text{II)}\quad \frac{dN_{\nu }}{dt}& =\frac{dN_{1}^{(a)}}{dt}=-\frac{%
dN_{2}^{(a)}}{dt}\underset{^{n_{i}^{(a)}>0}}{=}B\rho _{\nu }^{0}\left(
n_{1}^{(a)}+n_{\nu }n_{1}^{(a)}-n_{\nu }n_{2}^{(a)}\right)
\end{align}

The steady-state solutions satisfy the \textit{equilibrium distributions}: 
\begin{equation}
\exp \left( -\frac{\Delta E}{k_{B}T}\right) =\frac{n_{2}^{(s)}}{n_{1}^{(s)}}=%
\frac{n_{1}^{(a)}}{n_{2}^{(a)}},\qquad n_{\nu }=\frac{1}{\exp \left( \frac{%
\Delta E}{k_{B}T}\right) -1}
\end{equation}%
Here, $T$ is the temperature of radiation and the system, and $T^{(a)}=-T$
is the intrinsic temperature of the antisystem. Radiation follows the
Bose-Einstein distribution and must have a positive temperature $T>0$.
Equilibrium between radiation and an antisystem at $T^{(a)}=-T$ can be
expected because both are indirectly equilibrated via the system.

However, this equilibrium is unstable. Small perturbations will drive the
antisystem toward either the intrinsic ground state ($n_2^{(a)} = 0$) or the
roof state ($n_1^{(a)} = 0$).

We define the effective entropy as: 
\begin{equation}
S_{\text{eff}}=k_{B}\sum_{i}\left[ \theta _{i}g_{i}n_{i}(1-\ln n_{i})+\bar{%
\theta}_{i}g_{i}\left( (1+n_{i})\ln (1+n_{i})-n_{i}\ln n_{i}\right) \right]
\end{equation}%
whose time derivative is given by: 
\begin{equation}
\frac{dS_{\text{eff}}}{dt}=k_{B}\sum_{i}\frac{dN_{i}}{dt}\left( \theta
_{i}\ln \left( \frac{1}{n_{i}}\right) +\bar{\theta}_{i}\ln \left( 1+\frac{1}{%
n_{i}}\right) \right)
\end{equation}%
Here, $\theta _{i}$ distinguishes system types and $\bar{\theta}_{i}$ is
defined as: 
\begin{equation}
\bar{\theta}_{i}=%
\begin{cases}
1, & \theta _{i}=0\ (\text{radiation}) \\ 
0, & \theta _{i}\neq 0\ (\text{system or antisystem})%
\end{cases}%
\end{equation}%
Substituting the kinetic equations into the entropy rate confirms
non-negativity of entropy production: 
\begin{align}
\text{I)}\quad \frac{dS_{\text{eff}}}{dt}& =k_{B}B\rho _{\nu }^{0}\left[
(1+n_{\nu })n_{2}^{(s)}-n_{\nu }n_{1}^{(s)}\right] \ln \left( \frac{%
(1+n_{\nu })n_{2}^{(s)}}{n_{\nu }n_{1}^{(s)}}\right) \geq 0 \\
\text{II)}\quad \frac{dS_{\text{eff}}}{dt}& =k_{B}B\rho _{\nu }^{0}\left[
(1+n_{\nu })n_{1}^{(a)}-n_{\nu }n_{2}^{(a)}\right] \ln \left( \frac{%
(1+n_{\nu })n_{1}^{(a)}}{n_{\nu }n_{2}^{(a)}}\right) \geq 0
\end{align}%
This confirms that the generalised kinetic equations remain consistent with
the \textit{second law of thermodynamics}.

\section{Thermodynamic antisystems: can they be observed experimentally?}

Is there anything in known physics that could represent an antisystem? The
most plausible candidate is bulk antimatter---that is, macroscopic
aggregates of antiparticles forming thermodynamically interacting
structures. The fundamental dilemma whether antimatter has systemic or
antisystemic properties is experimentally testable. However, while
individual antiparticles and simple antiatoms have been experimentally
created and studied, no bulk antimatter has been observed or produced in
sufficient quantity to assess its thermodynamic behaviour. Although the
hypothesis that bulk antimatter behaves as a thermodynamic antisystem
requires experimental confirmation or refutation---an issue discussed later
in this paper---we note here an important shared property of antisystems and
bulk antimatter: unless sufficiently isolated, neither can stably exist in
our world in appreciable quantities. This outlines difficulties in
experimenting with antimatter in two types of experiments that we consider
below --- despite the difficulties such experiments are possible at least in
principle even under current level of technology. If thermodynamic effects
are associated with antisystemic behaviour of antimatter and also with
environmental interference, the combination of these effects is likely to be
interpreted as an \textit{apparent CPT violation}, even if \textit{CPT
symmetry} is strictly preserved \cite{K-PhysA,SN-AS2021}.

\subsection{Making and collecting antiatoms}

While the concept of studying the thermodynamic behaviour of antimatter may
appear straightforward in principle---one might assume it suffices to
assemble a substantial quantity of antimatter and thermally isolate it---in
practice, this task is extraordinarily difficult. The key experimental
challenge lies not only in producing antimatter but in preventing it from
annihilating upon contact with ordinary matter. Current antimatter
experiments have therefore been confined to extremely dilute systems held in
ultra-high vacuum and strong electromagnetic traps. To date, the most
significant progress has been made with \textit{antihydrogen}, the simplest
neutral antiatom consisting of a positron bound to an antiproton \cite%
{H2anti2010}. Since 2010, collaborations such as ALPHA, ATRAP, and BASE at
CERN have succeeded in producing and trapping small numbers of antihydrogen
atoms. For example, the ALPHA collaboration has reported trapping up to
several hundred antihydrogen atoms at a time for durations on the order of
minutes (e.g. 1000 seconds), at temperatures as low as 0.5 K \cite%
{Amole2011, Andresen2011}. More recently, laser cooling of antihydrogen has
been demonstrated, reducing kinetic energies to the milli-Kelvin regime \cite%
{ALPHA2021Cooling}, enabling more precise radiation and spectroscopic
measurements and gravitational studies \cite{Ahmadi2018, ALPHA2023Gravity}.

\textsl{Using antihydrogen experiments to test thermodynamics of antimatter
was considered by Etesi \cite{Etesi2022}}. Our proposal is similar but
highlights some details: (i) comparing hydrogen and antihydrogen held under
identical conditions---i.e. in cryogenic, ultra-high-vacuum magnetic traps 
\cite{Gabrielse2008}---and (ii) examining adsorption/emission kinetics, as
outlined in the previous section. Still the difficulties of creating
antisystem would be difficult to overcome. The number densities involved in
experiments with antiatoms, however, remain extremely low---on the order of
10$^{3}$ to 10$^{4}$ atoms per cubic centimetre, which is many orders of
magnitude below the densities required for collective thermodynamic
behaviour. At such low concentrations, interactions between antiatoms are
negligible; the trapped antiatoms behave effectively as non-interacting
particles or autonomous quantum systems, each primarily interacting with the
trapping field. As such, they do not constitute a thermodynamic antisystem
in any meaningful sense---they do not exchange energy with one another or
establish a common temperature via collisions. Furthermore, any attempt to
increase the density of antimatter to form a bulk state faces immediate
risks of annihilation. Even as an autonomous quantum system, each
(anti-)atom may have some bias associated with time priming which is likely
to be too small for direct detection.

\subsection{High-energy collisions and the emergence of thermodynamic
behaviour}

While producing bulk quantities of antimatter is extremely difficult, there
exists a possibility---perhaps unexpected---of creating an antisystem on a
very small scale. Thermodynamic properties have been observed in high-energy
nuclear and hadronic physics. In particular, \textit{ultra-relativistic
heavy-ion collisions}---such as those conducted at the Relativistic Heavy
Ion Collider (RHIC) and the Large Hadron Collider (LHC)---can produce a
transient state of matter known as the \textit{quark--gluon plasma} (QGP) 
\cite{Nature2007}. This deconfined phase of quarks and gluons exhibits
macroscopic thermodynamic properties such as temperature, entropy, pressure,
and collective flow~\cite{Shuryak2005}.

When temperatures reach 150--170 MeV, QGP emerges within a thermalised
region having transverse radius of $r_{\text{QCP}}\approx 5$--$10$ fm (1 fm
= $10^{-15}$ m) and lifetimes of the order of $\tau _{\text{QCP}}\sim r_{%
\text{QCP}}/c$. Thermodynamic or thermodynamic-like properties, which
necessarily involve substantial loss of coherence (i.e. decoherence) and
entropy increase, emerge despite the small spatial extent and short duration
of the collision zone. High-energy collisions are primarily governed by
Quantum Chromodynamics (QCD)---a unitary, time-reversible framework that,
without additional assumptions and approximations, describes the strong
nuclear force and is deemed to be time-symmetric. As a unitary theory, QCD
cannot, in itself, describe effects associated with decoherence and entropy
increase. According to the key premise of this work, thermalisation and loss
of coherence are induced by true random fluctuations and, possibly, by
environmental interferences (although suggesting a specific interference
mechanism that can be effective within very short times characterising
hadron collisions is challenging \cite{Heinz2013, Busza2018}).

Notably, even high-energy \textit{proton--proton} (pp) and \textit{%
proton--nucleus} (pA) collisions exhibit collective behaviour, thermal-like
particle spectra \cite{Dusling2016, CMS2010}, and substantial correlations
indicating fluidic-type dynamics in at least some segments of the
interaction region. Even if not fully thermalised or equilibrated as in
heavy-ion collisions, these properties are strong indicators of transitional
or time-primed behaviour and deviation from unitary evolution, involving
decoherence and entropy increase. In such transitional regimes, the
thermalised region may be restricted to only a fragment of the collision
zone.

\subsubsection{Small-scale antisystems}

By analogy, one might hypothesise that thermodynamic antisystems could form
in high-energy antimatter collisions. However, a key distinction arises: the
formation of QGP in ordinary matter relies on rapid decoherence, energy
deposition, and thermalisation, driving the system toward a high-entropy,
strongly interacting state. This is characteristic of a
decoherence-dominated regime.

In contrast, if recoherence tendencies play a role---as expected in an
antisystemic regime---they would act toward reducing the effectiveness of
entropy-increasing processes, which are dominant in systemic environments.
These effects stem from the antisymmetric properties of random variations,
not from the unitarily deterministic and time-symmetric evolution prescribed
by QCD. Depending on the initial and final conditions affected by the global
arrow of time, and on how independent the antisystem remains during the
interaction, this suppression may be only partial rather than complete.

Under antisystemic conditions prescribed by CPT-invariant thermodynamics,
ultra-relativistic \textit{antiproton--antiproton} (or antinuclear)
collisions may therefore be somewhat less likely to result in a fully
thermalised QGP: compared with \textit{proton--proton} collisions, such
interactions are expected to produce fewer high-multiplicity events and show
weaker thermal signatures. The QCD-controlled (unitary) part of the dynamics
is the same in both systems; differences arise only from non-unitary
effects. In recoherence-influenced evolution existing under the auspices of
CPT-invariant thermodynamics, the mechanisms contributing to thermalisation
and entropy increase are expected to be weakened.

Producing heavy antinuclei in sufficient quantities would be of high
interest for analysing invariant properties of thermodynamics, but remains
prohibitively difficult at this stage \cite{MuB2011}.

\subsubsection{Colliding protons and antiprotons}

Colliding \textit{antiprotons} with \textit{protons} is easier to achieve in
practice than \textit{antiproton--antiproton} collisions but \textit{%
proton--antiproton} interactions involve additional effects---such as
electromagnetic attraction and valence-quark annihilation \cite{Dover1989}%
---that are absent in both \textit{proton--proton} and \textit{%
antiproton--antiproton} collisions. As a result, some specific features of 
\textit{proton--antiproton} interactions are not directly related to
thermodynamic properties of antimatter. At sufficiently high energies,
however, QCD dynamics dominates over electromagnetic forces and annihilation
channels, and the dynamical asymmetry between protons and antiprotons
becomes small \cite{Donnachie2002}. While a direct comparison between 
\textit{proton--proton} and \textit{antiproton--antiproton} collisions would
provide the most rigorous test of thermodynamic invariance, limited
experimental availability means that indications of antisystem behaviour
should instead be first sought in the extensively studied \textit{%
proton--antiproton} data.

A complication arises because both matter and antimatter---and therefore
both systemic and antisystemic characteristics---are present in \textit{%
proton--antiproton} collisions. One of these behaviours (most likely the
systemic type due to the global arrow of time) is expected to dominate the
dynamics. Nevertheless, more subtle signatures delaying thermalisation and
reducing multiplicities can still appear.

In this context, \textit{diffractive collisions}---which involve relatively
soft interactions and allow a degree of autonomy between the protonic and
antiprotonic subsystems, interacting but separated by a rapidity gap---may
be of interest for examining possible differences between protons and
antiprotons. While diffractive processes are soft and typically do not
produce thermalised QGP, they still involve diffractive dissociation
(decomposition) of at least one of the colliding hadrons. This entails a
loss of coherence and an associated, albeit more limited than during
thermalisation, increase in entropy. These processes are sensitive to
environmental interferences and time-priming effects that are not governed
by standard QCD. The advantage of diffractive collisions is that the
systemic--antisystemic differences can be examined within the same
experimental setup by comparing diffractive decomposition on the proton and
on the antiproton sides. If thermodynamics is CPT-invariant, diffractive
decomposition and associated loss of coherence\ of the proton would be more
likely than that of the antiproton. Note that these effects are not
discriminated by QCD, for which proton-on-antiproton and
antiproton-on-proton diffraction are conceptually the same, or by
CP-invariant thermodynamics.

\subsubsection{False CPT violations}

If any asymmetry is observed between QGP formation in \textit{proton--proton}
and \textit{antiproton--antiproton} collisions, it may be superficially
interpreted as a CPT violation. However, such asymmetries can naturally
arise from differences in entropy dynamics or time-directional behaviour of
systems and antisystems, even if CPT symmetry remains strictly preserved.
Thermalisation and QGP formation involve stochastic and thermodynamic
processes---including decoherence and likely entropy increase---that extend
beyond the unitary and time-reversible framework of QCD. Misapplication of
unitary reasoning to entropy-increasing processes can produce apparent CPT
violations in a universe that is fundamentally CPT-symmetric \cite{K-PhysA}.
If observed in future experiments, such differences would be more naturally
explained by antisystemic behaviour of antimatter than by a fundamental
violation of CPT symmetry. While challenging, such experiments are feasible
with current technology.

\section{Conclusion}

This work explores the thermodynamics and kinetics of \textit{thermodynamic
antisystems}---theoretical constructs whose thermodynamic time runs in the
opposite direction to that of conventional systems. We assume that \textit{%
true randomness} is inherently present in nature: while \textit{%
deterministic physical laws} are fundamentally \textit{time-reversible},
even relatively small random effects introduce irreversibility, serving as a 
\textit{time primer} that initiates \textit{irreversible processes} and
establishes the thermodynamic \textit{arrow of time}. While the nature of
randomness is a philosophical question, as shown in Appendix A it also has
physical implications.

The presence of true randomness makes it possible, at least in principle, to
impose two \textit{low-entropy temporal boundary conditions} on the
Universe: the conventional initial condition in the remote past, and a final
condition in an even more remote future, as proposed by Schulman. Whether
such a \textit{final condition} is actually imposed is currently unknowable
and, most likely, practically untestable under present conditions.

Regardless of whether the Schulman condition is (will be) actually applied
to the Universe, its logical possibility is reflected in the laws of
physics, which permit the existence of \textit{thermodynamic antisystems}.
These are characterised by \textit{entropy} that decreases or remains
constant forward in our time and, in principle, local sufficiently isolated
antisystems can exist in our time. While thermodynamics generally favours
energy and mass transfer from antisystems to conventional systems, \textit{%
thermal} \textit{equilibrium} between the two is theoretically possible but
only under special condition: the \textit{intrinsic temperature} in either
the system or antisystem must be \textit{negative}. Equilibrium between
radiation and antisystem is also theoretically possible but only when the 
\textit{intrinsic temperature} of the antisystem is negative.

The \textit{kinetic equations} describing energy exchange between systems
and antisystems---as well as between antisystems and radiation---modify
conventional kinetic theory and Einstein's radiation equations. These
equations indicate that even if \textit{equilibrium} between an antisystem
and a system or radiation is achieved, it remains \textit{unstable}.

While \textit{antisystems} are permitted by the laws of physics---assuming
physical randomness is real---the question remains whether they actually
exist in nature or can be artificially created. The only physical entity
known to potentially exhibit antisystem-like behaviour is \textit{antimatter}%
, which must form either thermodynamic systems (CP-invariant thermodynamics)
or thermodynamic antisystems (CP-invariant thermodynamics). This fundamental
dillemma is experimentally testable, at least in principle, even under the
current level of technology. If substantial quantity of antimatter can be
created and isolated from ordinary matter, its thermodynamic and kinetic
properties can be examined, although this remains technically challenging.
An alternative and apparently simpler way to examine the thermodynamic
properties of antimatter is to compare entropy-related, non-unitary effects
in \textit{proton--proton} and \textit{antiproton--antiproton collisions}.
CPT-invariant thermodynamics provides a unified framework connecting two of
nature's most profound asymmetries: the temporal asymmetry between past and
future, and the material asymmetry between matter and antimatter.
CPT-invariant thermodynamics also has cosmological implications as it
favours relatively uniform conditions for early Universe.

\section*{Disclosure statement}

No potential conflict of interest was reported by the author.

\section*{Funding}

The author's work is supported by the Australian Research Council.

\appendix

\section{Interpretations of randomness and their implications for entropy
and time symmetry}

While the existence of randomness in nature is widely accepted, its
fundamental interpretation is subject to debate---most notably between
objective (\textit{ontic}) and subjective (\textit{epistemic}) views---with
important implications for the treatment of the direction of time.

\subsection{Subjective treatment of randomness}

Consider a coin toss. The outcome---heads or tails with equal
probability---is typically interpreted as \textit{epistemically random}: if
we knew the exact initial conditions, we could, in principle, simulate the
toss using deterministic dynamical equations and predict the result. In this
case, the randomness arises from our lack of knowledge, not from any
inherent indeterminacy in nature.

This line of argument is used not only in classical physics but also in
quantum mechanics. Consider \textit{decoherence}: quantum phases become
randomised and the components of a superposition lose their mutual
correlations, converting the superposition into a quantum mixture. From an 
\textit{epistemic} perspective, this randomness is not \textquotedblleft
real\textquotedblright\ but reflects our ignorance of unavoidable
environmental interactions. \textit{Environmental theories of decoherence},
which attribute the apparent randomisation of the wavefunction to coupling
with unobserved surroundings, therefore belong to the epistemic
interpretation of randomness. If we knew these interactions in detail, we
could in principle predict the final state exactly; in practice, we must
average over (trace out) the unknown \textit{environmental} degrees of
freedom, which yields the \textit{apparent randomness} \cite%
{Zurek1982,Zeh2007}.

Even if appearance of randomness may indeed be\ related to our ignorance,
predicting the exact outcome may be extremely difficult in practice. To
remain consistent with reality, we may concede that some degree of \textit{%
physical randomness} is already present in nature---say, due to thermal
fluctuations---and that it is impossible to know the initial conditions
exactly. This limitation explains our practical difficulties in predicting
the outcome. However, the amount of \textit{uncertainty} present in nature
is preserved in this model: evolution governed by deterministic equations
(even when applied to distributions) conserve fine-grained entropy and do
not increase initial randomness. This appears to contradict the observed
fact that entropy increases irreversibly throughout the universe.

This apparent contradiction---between the \textit{entropy-conserving} nature
of deterministic dynamics and the observed \textit{irreversible increase of
entropy}---lies at the heart of the second law of thermodynamics. One
traditional approach to resolving it invokes a \textit{subjective}
interpretation: while the fundamental laws are exact and true physical
entropy does not increase, we perceive an entropy increase by \textit{%
coarse-graining} distributions and observing a simplified, yet in some ways
more useful, description of the system. In this view, entropy growth is not
physically real but rather an artifact of our limited resolution and
descriptive tools. Even if we acknowledge the presence of \textit{physical
randomness}---such as thermal fluctuations---the entropy increase in this
model remains illusory, a convenient interpretation rather than an intrinsic
physical process. While subjective models can be useful for constructing
descriptions of physical phenomena, this convenience is not a substitute for
understanding \textit{objective reality}.

\subsection{Objective randomness is present in nature}

Consider a quantum system in a pure superposition state $\Psi =(|\uparrow
\rangle +|\downarrow \rangle )/\sqrt{2}$, which after performing a
measurement falls into either $|\uparrow \rangle $ or $|\downarrow \rangle $
state with equal probability. No amount of prior knowledge about the initial
state allows us to predict the outcome. The process is, therefore,
objectively random.

The objective perspective on randomness does not deny the existence of
subjective (\textit{epistemic}) randomness, but instead asserts that true (%
\textit{ontic}) randomness exists in nature and that its quantity increases
over time. Indeed, if we accept the physical reality of entropy increase, we
are compelled to also accept that randomness itself must be real and must
emerge dynamically during the evolution of the universe. This true
randomness---an irreducible, intrinsic feature of physical laws---is thus
responsible for the uncertainty associated with physical entropy present in
the Universe and for its continuing growth in time. In this view, randomness
is not merely a reflection of \textit{incomplete knowledge} but a genuine 
\textit{physical process} that injects uncertainty into the system over time.

Such randomness may arise from stochastic components of fundamental
interactions, particularly during \textit{decoherence} or measurement-like
events that disrupt quantum coherence and yield statistical mixtures. The
dynamics of a quantum system can be represented by the amplitudes of its
energy eigenstates, which are complex and thus characterised by both
magnitudes and phases. An \textit{intrinsic interpretation of decoherence}
treats the loss of coherence as an objective process of randomisation of
relative phases by physical stochastic disturbances and not as a result of
mere lack of knowledge. Therefore, \textit{intrinsic decoherence}
corresponds to an \textit{ontic} understanding of randomness, with \textit{%
decoherence} viewed as the \textit{fundamental physical process priming the
direction of thermodynamic time} \cite%
{Milburn1991,Zeh2007,Bassi2013RMP,Beretta2015}.

Similarly, classical or relativistic equations---when augmented with
physically motivated stochastic terms, rather than merely
coarse-grained---can lead to genuine entropy increase. These processes,
governed by \textit{probabilistic rules} rather than deterministic equations
alone, introduce new entropy into the system. \textit{Physical entropy} is
thus not conserved, but grows dynamically as \textit{ontic randomness}
transforms pure or ordered states into mixed or disordered ones.

While the \textit{reality of entropy increase} suggests the reality of 
\textit{physical randomness}, this randomness must, on the one hand, exist
to initiate entropy growth, and on the other hand, remain sufficiently small
so as not to undermine the high accuracy of known deterministic laws. This
random process with tiny magnitude and profound significance to time-directional 
properties of reality is called \textit{time primer}. While the overall formulation is time-symmetric, the time primer acts locally in a time-asymmetric way. By incorporating stochastic terms into 
the dynamical equations---terms that
obey probabilistic laws---we arrive at a model involving \textit{stochastic
differential equations }\cite{Entr2025a}.

In this framework, the deterministic terms reflect classical, relativistic,
or quantum dynamics, while entropy production emerges as a direct
consequence of physical randomness. This perspective allows the second law
of thermodynamics to be understood not as a by-product of coarse-graining or
limited knowledge, but as a fundamental principle rooted in the ontic
structure of nature.

\subsection{Comparisons of the interpretations}

While different examples---such as a coin toss or quantum spin---are helpful
for illustrating \textit{subjective} and \textit{objective} interpretations
of \textit{randomness}, the distinction between these interpretations lies
not in the application domain---classical or quantum---but in how we
understand \textit{observed reality}. It is difficult to deny that both
types of randomness are present in nature and can intermix, often leading to
the same or similar mathematical models. Coarse-graining in Hamiltonian
systems with dynamical mixing can produce effects that resemble those of
systems with small random disturbances. However, this resemblance is
superficial: in one case, the effective randomness associated with
coarse-graining is \textit{epistemic}; in the other, it is an \textit{ontic}
input to the dynamics. While it may be more convenient to use deterministic
equations with some added roughening than to explicitly model stochastic
processes and the outcomes might appear similar, the physical
interpretations differ: are we describing reality as it is, or merely in a
way that is convenient for us?

The unpredictability of the \textit{two-spin quantum state} mentioned above
is persuasive evidence for existence of \textit{objective randomness}. Yet
one may argue that the outcome of a quantum experiment depends on the joint
state of the system, measuring apparatus, and observer. To predict the
result precisely, we would need complete knowledge of this entire composite
system---something practically, and perhaps fundamentally, impossible---thus
leaving room for \textit{epistemic explanations}. In broad terms, we can
distinguish two frameworks: one stressing the reality of the physics we
study (an ontic stance), and the other emphasising our subjective
interpretation of outcomes (an epistemic stance). The philosophical
distinction between these perspectives represents two coherent systems of
thought; in practice, we can only show how particular arguments align with
one or the other, rather than decisively proving either framework.

\subsection{Consequences for the arrow of time}

\textsl{The ontic view treats stochastic time-priming as a real, local
mechanism that, alongside the Universe's low-entropy beginning, drives
irreversible entropy growth. The epistemic view maintains time-symmetric
laws and constant fine-grained entropy; the observed arrow results from
coarse-graining and incomplete information given low-entropy initial
conditions.}

\textsl{Why, then, would anyone concern themselves with such philosophical
subtleties in applied contexts? In fact, they have direct implications for
our consideration of the \textit{arrow of time} and its link with the
initial conditions imposed on the Universe. At this point, we invoke \textit{%
Reichenbach's principle of the parallelism of entropy increase} and consider
a \textit{gedankenexperiment} that can, at least in principle, test for the
presence of a \textit{time primer} \cite%
{Reichenbach1971,Klimenko_2019,Klimenko2021b}. }

\begin{figure}[h]
\begin{center}
\includegraphics[width=14cm,page=4,trim=1.2cm 5cm 0.8cm 5cm, clip ]{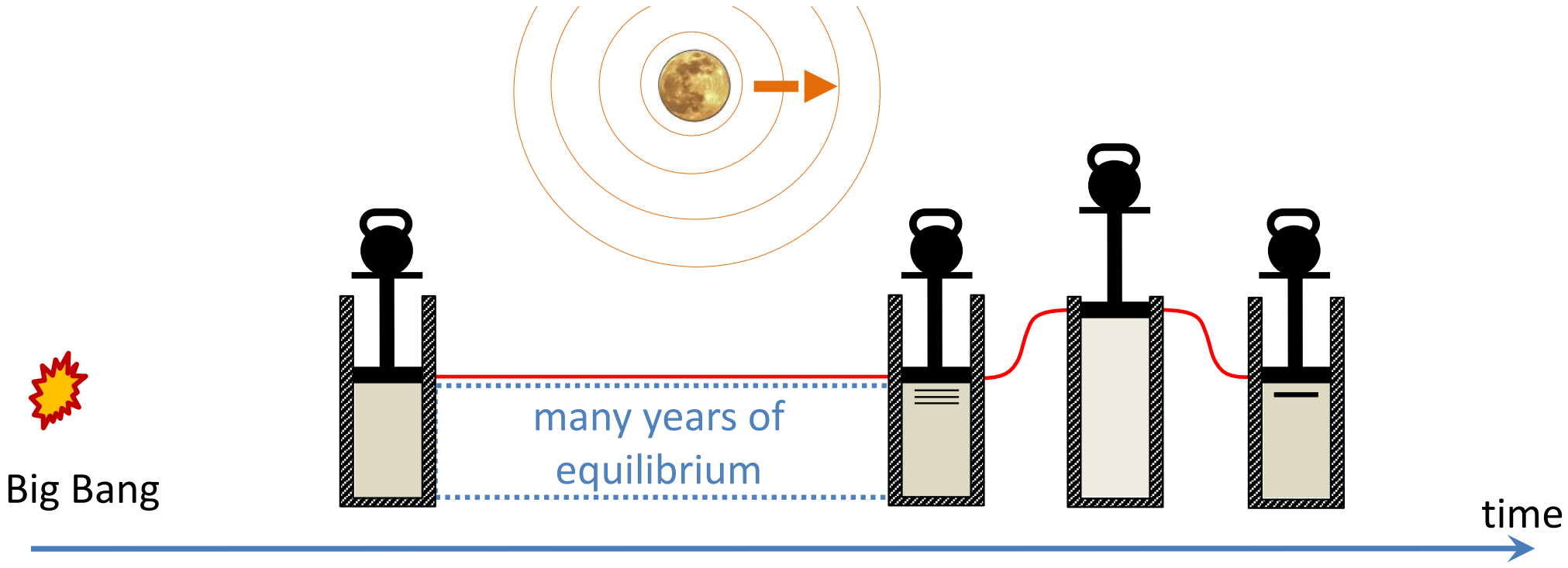}
\textsl{\caption{\noindent
 Schematic illustration of the {\it gedankenexperiment}: a thermodynamically isolated system is screened from the Big Bang by many years of equilibrium and then subjected to a time-symmetric disturbance of the gravitational field. Does an arrow of time emerge in this system, or is its response remains time-symmetric? 
The conventional response of a gas-filled cylinder to a slow disturbance is approximately time-symmetric. However, as the piston motion becomes sufficiently rapid, this symmetry breaks: the rarefaction wave generated during expansion differs markedly from the shock wave formed during compression.
 } } 

\label{fig4} 
\end{center}
\end{figure}

\textsl{Imagine a thermodynamic system that has been screened from the
initial conditions imposed on the Universe by a long period of complete
equilibrium, isolated from the cosmos, and then subjected to a single
deterministic, localised, time-symmetric disturbance (say, by a
gravitational field, as illustrated in Figure \ref{fig4} while remaining
thermodynamically isolated. Does the system's response have to be \textit{%
time-symmetric}? }

\textsl{The epistemic interpretation---which denies the existence of true
randomness---answers in the affirmative: the initial cosmological
conditions, which are solely and directly responsible for the direction of
time, cannot exert a direct influence on our system, while the deterministic
laws of physics governing it remain time-symmetric. Hence, the increase of
entropy observed in the surrounding world---subjective according to the
epistemic stance---would cease to operate in this system, since any entropy
increase, being \textit{time-asymmetric}, would contradict those laws. This
interpretation appeals to the low-entropy Big Bang, which is regarded as the
direct-action trigger of the arrow of time, but how could such initial
conditions affect a system that has long been in equilibrium and is
thermodynamically isolated? The epistemic view must concede the arrow
disappears in our experiment---unless it quietly re-imports a `time primer'
as ignorance-driven pseudo-randomness, somehow passed from the wider
Universe to the system.\textquotedblright\ }

\textsl{The \textit{ontic interpretation} leads to a different prediction.
The initial cosmological conditions initiate a persistent \textit{time primer%
}---stochastic fluctuations that are physically present within every
thermodynamic system---and these drive irreversible behaviour described by
the direct (forward) Fokker--Planck dynamics. Even when thermodynamically
screened, the system's entropy can still increase because these fluctuations
are physically real and generate entropy production whenever they can. The
system illustrated in Figure 4 would respond time-asymmetrically to rapid
changes in volume, producing a rarefaction wave during expansion and an
entropy-increasing shock during contraction. The initial conditions of the
Universe---though crucial for its overall evolution---remain outside the
scope of our immediate consideration. }

\textsl{This thought experiment relates \textit{ontic} and \textit{epistemic}
perspectives to the emergence of thermodynamic behaviour in isolated systems
screened from cosmological initial conditions. The experiment leans towards
the ontic interpretation but cannot be taken as proof, since the \textit{%
ontic} and \textit{epistemic} views diverge \textit{philosophically} and
constitute two alternative, self-consistent interpretative frameworks. }

\subsection{Implications for two-time boundary conditions}

The distinction becomes even more significant when we explore the
possibility of imposing\textit{\ two temporal boundary conditions}---one in
the distant past and another in the even more distant future, as originally
suggested by Schulman \cite{Schulman1997} and discussed in Section \ref%
{sec21} of this work. Stochastic equations naturally accommodate such
conditions, forming a class of stochastic problems known as Markov bridges,
where processes are conditioned on both endpoints. With some clever
mathematical manipulations involving coarse-graining, two-time boundary
conditions can be approximately emulated in coarse-grained models of systems
with dynamical mixing, yielding similar global effects \cite{Schulman1997}. 
\textsl{Scharnhorst et al. \cite{BoltzmannBridges2024} put forward epistemic
arguments in favour of two-time boundary conditions.}

However, these two approaches reflect fundamentally different conceptions of
reality. In the \textit{ontic randomness model}, the formally time-symmetric
laws of nature are effectively split into two dependent but distinct
time-asymmetric stochastic processes: one evolving forward in time and the
other backward. These processes are governed by coupled but fundamentally
different stochastic differential equations---characterised by direct or
inverse parabolicity---and both describe physically admissible dynamics. In
ontic interpretation, these solutions are not merely mathematical
constructs, but represent processes that are permitted by the laws of nature
and \textit{exist or can, in principle, exist} in reality. The inclusion of
stochastic terms reflects intrinsic physical randomness, which drives
entropy production and breaks time symmetry at the level of observed
behaviour. Thus, the \textit{ontic approach} asserts the physical
existence---or at least the physical possibility---of such local solutions,
while leaving the actual boundary conditions imposed on the Universe outside
immediate consideration. In contrast, the \textit{epistemic model} treats
effective randomness as a subjective artefact of limited knowledge. Its
apparent time-asymmetric behaviour arises as our \textit{subjective
interpretation} of the effect of the objective boundary conditions through
coarse-graining, and corresponds to physical reality only insofar as both
temporal boundary conditions are actually imposed on the system and
considered as the central element of the interpretation.

\section{\textsl{Early Universe when considered from the perspective of
CPT-invariant thermodynamics}}

This appendix summarises the main implications of CPT-invariant
thermodynamics for cosmological evolution in the early universe, implying a
hot Big Bang. It presents a general framework rather than any detailed
theory. The analysis of a low-entropy Big Bang should also be applicable to
a low-entropy Big Crunch, albeit after a CPT transformation.

\subsection{Bang with thermodynamic time freeze}

As the initial state of the Universe after the Big Bang contains equal
amounts of matter and antimatter, the 50:50 mixture completely stalls
thermodynamic time. This may resemble the Hartle--Hawking \cite%
{HH-NoBoundary1985} \textquotedblleft no-boundary\textquotedblright\
universe without a beginning, yet there is a principal difference: our
Universe retains a Lorentzian interval at its origin. All dynamical and
relativistic equations remain valid---the only feature that disappears is
the thermodynamic arrow of time. Let us examine this peculiar state in more
detail.

The entropy of such a mixture cannot change; nevertheless, the state is not
necessarily one of thermal equilibrium, although canonical typicality
suggest likelihood of thermalisation. The parameters of the mixture can
evolve neither toward nor away from equilibrium. Conventional temporal
causality is absent---past and future are interdependent. Yet the Universe
still evolves metrically as $a=a(t)$ under gravitational effects determined
by the FRW (Friedmann-Robertson-Walker) equations (or an equivalent theory),
where $a$ is the cosmological scale factor \cite{Peebles1993}.\ These
equations remain unchanged, since they preserve entropy. Indeed, the cosmic
continuity equation 
\begin{equation}
\frac{d\rho }{dt}+\frac{1}{a^{3}}\frac{da^{3}}{dt}\left( \rho +\frac{P}{c^{2}%
}\right) =0
\end{equation}%
is combined with the 1st law of thermodynamics 
\begin{equation}
d(a^{3}c^{2}\rho )=TdS-Pda^{3}=c^{2}\rho da^{3}-c^{2}\left( \rho +\frac{P}{%
c^{2}}\right) da^{3}=-Pda^{3}
\end{equation}%
Hence, $TdS=0$ and entropy remains constant in conventional FRW cosmology.

The system, however, does not evolve from past to future but responds to the
current value of $a$, depending simultaneously on both temporal boundaries.
The equilibrium can be regarded as achieved in the limit $T\rightarrow
\infty $, but as $a$ increases and the Universe cools, the intrinsic
temperatures of matter and antimatter remain equal while no longer being in
mutual equilibrium. Radiation remains predominantly coherent and, in this
sense, possesses an effectively infinite temperature, though its total
energy decreases as $a$ increases. This energy reduction is a dynamic but
reversible effect arising from the changing space--time geometry and is
identical to that in conventional relativistic cosmology.

Now we arrive at the principal constraint imposed by CPT-invariant
thermodynamics on the Universe's initial state: it must be sufficiently
uniform that the equations of general relativity do not produce black or
white holes. Indeed, the formation or disappearance of such horizons would
entail a large change in entropy, which is prohibited in our early Universe.
Hence, \textit{the very earliest state of the Universe is a sufficiently
uniform configuration---parametrised by the scale factor a---that
necessarily implies low entropy.} The state of the Universe depends on time,
though not through conventional temporal evolution; instead, it represents
an interdependent configuration in which past and present are inseparably
linked. At this stage, the entire Universe is interdependent and does not
face the problem of restricted causal horizons.

\subsection{Thermodynamic time unfreezes}

As the Universe expands, photon energies decrease, becoming increasingly
insufficient to produce particle--antiparticle pairs. The number densities
of massive (i.e. with the rest mass $m>0$) species are then suppressed by
the Boltzmann factor $\sim \exp (-m/(k_{B}T))$, leading to a transition from
relativistic to non-relativistic behaviour, exponential depletion, and
eventual decoupling of matter and antimatter as pair production becomes
ineffective. This marks the onset of the radiation-dominated era, which
conventionally extends from the first seconds to roughly $5\times 10^{4}$
years after the Big Bang.

As the abundances of both matter and antimatter diminish, small regional
excesses of one over the other are likely to arise. Thermodynamic time then
advances locally where matter is in excess and reverses where antimatter
prevails. This drives the local formation of systems and antisystems and
induces energy flow from antimatter-dominated regions toward
matter-dominated regions, which is controlled by transport properties in
opaque conditions. The temperature drops in antisystemic regions resulting
in further drop of radiation energy and density, stimulating anihilations
and leaving only antimatter that is prevalent in antisystemic regions. This
promotes early transition from radiation domination to antimatter domination
in the antisystemic regions. The differentce in intrinsic temperatures
promotes thermo-diffusive unmixing: antimatter further collects within
antisystemic regions and matter within systemic regions. If direct
matter--antimatter conversion is allowed (i.e., baryon-number violation),
then CPT-invariant thermodynamics would also favour the conversion of
antimatter into matter (forward in our time) but, it seems, that
gravitational instability would now play a major role in antisystemic
regions.

\subsection{Gravitational collapse of antimatter}

The conventional picture assumes a small excess of matter over antimatter,
so that antimatter disappears quickly after the
relativistic-to-non-relativistic transition. Even within this scheme, it is
likely that antimatter survives in some regions. Etesi \textsl{\cite%
{Etesi2022}} proposes an alternative in which the continued expansion of the
Universe slows annihilation kinetics, allowing a fraction of order 10$^{-9}$
of both matter and antimatter to persist through the radiation-dominated
era. In either case, CPT-invariant thermodynamics predicts energy loss by
antimatter and consequent unmixing or segregation (see Section 5.4).

The final stage is the gravitational collapse of antisystemic regions as
their intrinsic temperature falls and the pressure that offsets gravity
diminishes. The sequestration of antimatter into black holes was suggested
by Etesi \cite{Etesi2022}, whose collapse model is based on the analysis of
dust stars. While Etesi's central idea of sequestering antimatter into black
holes seems fundamentally correct or at least plausible---it is indeed
difficult to imagine how antimatter could persist in our Universe under
CPT-invariant conditions---the specific mechanism he proposed is analogous
to pressure collapse illustrated in Figure 3---seems less likely than the
thermal mechanism considered here.

Stability of gravitational disturbances of density $\rho =\rho _{0}+\,\delta
\rho $ is controlled by Jeans equation \cite{Peebles1993} 
\begin{equation}
\frac{\partial ^{2}\delta \rho }{\partial t^{2}}+2H\frac{\partial \delta
\rho }{\partial t}=-c_{s}^{2}k_{\delta }^{2}\delta \rho +4\pi G\rho
_{0}\,\delta \rho .  \label{Jeans}
\end{equation}%
where $G$ is the gravitational constant, $c_{s}$ is the adiabatic speed of
sound, $k_{\delta }$ is the wavelength, and $H=\dot{a}/a$ is the Hubble
expansion rate. As a side effect of the decrease in intrinsic temperature and the early transition from radiation
domination to antimatter domination in the antisystemic regions, the speed
of sound $c_{s}$ drops in these regions from $c_{s}=c/3$, where $c$ is the speed of light,
to, say, $c_{s}\sim (k_{B}T/m_{p})^{1/2}\sim 15~\mathrm{km\,s^{-1}}$ which
is likely to cause gravitational instability due to prevalence of the last
term in equation (\ref{Jeans}) and collapse of antisystemic regions into
black holes. The direction of time for collapsing horizons (distinguishing
black holes from white holes) is determined by the surrounding environment,
where the conventional arrow of time prevails. Once antimatter is isolated
and locked by gravity, radiation becomes equilibrated solely with matter and
acquires the conventional forward-time entropy and thermodynamic
distribution.

\bibliographystyle{unsrt}

\end{document}